\documentclass[final,5p,times,twocolumn]{elsarticle}

\usepackage{amssymb}
\usepackage{tuda-pgfplots}
\usepackage[colorlinks = true,
linkcolor = blue,
urlcolor  = blue,
citecolor = blue,
anchorcolor = blue]{hyperref}
\usepackage{amsmath}

\usepackage{tikz}
\usetikzlibrary{patterns,spy,positioning,calc,arrows,shapes.geometric,shapes.multipart,arrows.meta}

\usepackage{bm}
\usepackage{xcolor}
\usepackage{listings}
\usepackage{upquote} 
\usepackage{siunitx}
\usepackage{subcaption}
\usepackage{tabularray} 
\usepackage[capitalize]{cleveref}
\crefname{algocf}{Alg.}{Algs.}   
\Crefname{algocf}{Alg.}{Algs.}

\usepackage{epigraph} 

\usepackage[boxed]{algorithm2e} 
\SetAlgoCaptionSeparator{:} 
\SetAlCapHSkip{0pt}
\SetKwProg{Fn}{function}{}{end}
\SetAlCapNameFnt{\footnotesize}
\SetAlCapFnt{\footnotesize\normalfont}

\newcommand{\omegaMech}{\omega_{\mathrm{me}}}
\newcommand{\omegaMechRef}{\omega_\mathrm{me}^{\mathrm{ref}}}
\newcommand{\Tref}{T^\mathrm{ref}}

\newcommand{\State}{y}
\newcommand{\StateVec}{\mathbf{\State}}
\newcommand{\StateVecDer}{\dot{\StateVec}}

\newcommand{\Zero}{\mathbf{0}}
\newcommand{\MassMat}{\mathbf{M}}
\newcommand{\StiffMat}{\mathbf{K}}

\newcommand{\rhs}{f}
\newcommand{\rhsVec}{\mathbf{\rhs}}

\newcommand{\idxEl}{\mathbf{i}_\mathrm{el}}
\newcommand{\keep}{\mathrm{k}}
\newcommand{\remove}{\mathrm{r}}
\newcommand{\red}{\mathrm{red}}
\newcommand{\dof}{\mathrm{dof}} 
\newcommand{\Conditions}{C}
\newcommand{\CondMat}{\mathbf{\Conditions}}
\newcommand{\condVec}{\mathbf{b}}
\newcommand{\GiveMatrix}{\mathbf{G}}
\newcommand{\HMatrix}{\mathbf{H}}
\newcommand{\lagrVec}{\bm{\lambda}}

\newcommand{\myIntSpace}[5][inline]{%
	\ifthenelse{\equal{#1}{limits}}{%
		{\int\limits_{#2}^{#3} #4 \, \mathrm{d}#5}
	}{%
		{\int_{#2}^{#3} #4 \, \mathrm{d}#5}
	}%
}

\journal{SoftwareX}

\makeatletter
\DeclareCaptionFont{debugsize}{%
	\typeout{Caption font size: \f@size pt}%
}
\makeatother

\begin{document}
\renewcommand{\labelenumii}{\arabic{enumi}.\arabic{enumii}}

\begin{frontmatter}



\title{AMIGA -- A Magnetic Isogeometric Analysis Framework for Electric Machines}


\author{Michael Wiesheu\textsuperscript{1}}

\address{\textsuperscript{1}Technical University of Darmstadt, Computational Electromagnetics Group, Schlossgartenstrasse 8, 64289 Darmstadt, Germany}

\begin{abstract}
	This contribution presents AMIGA -- A Magnetic Isogeometric Analysis framework for simulating electric machines in MATLAB. The software supports electric circuits, 2D finite element discretizations, as well as field-circuit and rotational coupling. The modular, object-oriented design based on the definition of local contributions (primitive stamps) allows for a general solver structure for solving coupled machine simulations with predefined static, \mbox{(multi-)harmonic} or transient solvers. The paper explains the basic code structure and demonstrates the implemented features with various examples. 
	The support of conventional finite elements and Isogeometric Analysis makes AMIGA a valuable tool for both machine designers and researchers.
\end{abstract}


\end{frontmatter}


\section*{Metadata}
\vspace{-0.25cm}
\begin{table}[!h]
	\footnotesize
\begin{tabular}{l p{3.3cm} p{3.9cm}}
\hline
\textbf{Nr.} & \textbf{Code metadata description} & \textbf{Metadata} \\
\hline
C1 & Current code version & 1.0.0 \\
C2 & Permanent link to code/repository & \href{https://github.com/MichaelWiesheu/AMIGA}{github.com/MichaelWiesheu/AMIGA} \\
C3 & Legal Code License   & GPL-3.0 \\
C4 & Code versioning system used & git \\
C5 & Software code languages, tools, and services used & MATLAB \\
C6 & Compilation requirements, operating environments \& dependencies & MATLAB R2022b or later, curve fitting toolbox, optimization toolbox \\
C7 & If available Link to developer documentation/manual &  \\
C8 & Support email for questions & michael.wiesheu@tu-darmstadt.de \\
\hline
\end{tabular}
\end{table}

\section{Motivation}
\label{sec:Motivation}
\noindent
The demand for electrification is rapidly rising. For electric machines, the technical targets are a \SI{50}{\percent} increase in power density and a \SI{33}{\percent} decrease in cost from 2025 to 2035~\cite{USDrive_2024aa}. Alongside analytical and experimental methods, simulation tools have become an integral part for designing electric machines. Rather recently, Isogeometric Analysis (IGA) has gained interest in the computational electromagnetics community \cite{Hughes_2005aa,Bontinck_2017ag}. The spline-based geometry description of IGA allows for an exact mapping of conic sections, which is especially advantageous for electric machines. Furthermore, using splines as basis functions for the Finite Element (FE) space enables higher-order solutions with an increased accuracy per degree of freedom (DOF) compared to conventional FE. IGA also enables new optimization approaches, as the control points involved in the spline definition provide a versatile means for parameter and shape optimization \cite{Wiesheu_2024aa}. The aim of this work is to describe the AMIGA code, which is a framework for simulating electric machines with special emphasis on IGA.

The most prominent open-source software for magnetic simulations is FEMM~\cite{Meeker_2018aa}. Due to its easy accessibility, several free programs that facilitate electric machine simulation have been developed using FEMM as back end, such as SyR-e~\cite{Ferrari_2026aa}, Pyleecan~\cite{Bonneel_2018aa}, PeMSyn~\cite{de_Andrade_2019aa}, and the tool published in~\cite{Schugardt_2024aa}. Others use their own code base, such as SMEKlib~\cite{Lehikoinen_2018aa}, \mbox{MotorAnalysis-PM}~\cite{Kuptsov_2019aa}, and \mbox{EMDLAB}~\cite{Jamali-Fard_2025aa}. 
However, all frameworks mentioned are in some way restricted with regard to the machine type (PMSM/IM), analysis type (static/harmonic/transient), or operating system (Windows/Linux/macOS). Also field-circuit coupling, which is necessary for more complex settings, is usually not included. In addition to machine-specific software, general-purpose tools such as GetDP~\cite{Dular_1998ac} or Elmer~\cite{Ponomarev_2014aa} provide basic functionality and allow for 3D simulations. However, due to their broader scope, the application to electric machines is not always straightforward. 


\section{AMIGA Software Description}
\label{sec:Software}
\noindent
These problems are addressed with AMIGA -- a modular MATLAB framework that covers the core components needed for electric machine simulation. Electric circuits are supported with Modified Nodal Analysis (MNA), Modified Loop Analysis (MLA), and Magnetic Oriented Nodal Analysis (MONA) \cite{Parodi_2018aa,Cortes-Garcia_2022ab}. Two-dimensional field discretizations are implemented with standard FE and IGA. To make it as easy as possible for new users to get started, the FE implementations are compatible with FEMM \cite{Meeker_2018aa}, i.e., materials from the FEMM material library are accessible and meshes from \textit{.ans} files may be imported. In addition, \textit{.msh} meshes exported from gmsh \cite{Geuzaine_2009ab} are supported. Currently, first- and second-order triangular basis functions are implemented. The IGA functionality is based on the NURBS package \cite{NURBS_2021aa} and GeoPDEs \cite{Vazquez_2016aa}. As the geometry definition for IGA is usually more involved, various parametrized geometry templates are provided. These can also be exported and imported, e.g., in gmsh. Coupling of field and circuits is generally achieved with stranded and solid conductor models \cite{Bedrosian_1993aa,Melgoza-Vazquez_2017aa}. The rotational rotor-stator coupling is supported via Harmonic Mortaring \cite{De-Gersem_2004ad,Egger_2022ab} and the Air-Gap Element \cite{Abdel-Razek_1981aa,Abdel-Razek_1982aa}. These methods are preferred (e.g. over locked step/moving band techniques) because they allow for non-conforming interfaces which often occur with IGA. Further, they enable very efficient rotation updates and are differentiable with respect to the rotation angle, which is advantageous for transient simulations.


\subsection{Software Architecture}
\label{sec:Software:Architecture}
\noindent
The structure of AMIGA is object oriented and organized in a very modular way. Independently of the underlying physical equations, the resulting matrix system is assumed to lead to a state equation of the form
\begin{align}
	\mathbf{M}(t, \mathbf{y}) \dot{\mathbf{y}} + \mathbf{K}(t, \mathbf{y}) \mathbf{y} + \mathbf{f}(t, \mathbf{y}) = \mathbf{0}
	\label{eq:Software:StateEq}
\end{align}
with mass matrix $\mathbf{M}$, stiffness matrix $\mathbf{K}$, and force vector $\mathbf{f}$. All unknowns are collected in the state vector $\mathbf{y}$. 
The exact composition of the system matrices and unknowns will change depending on the problem at hand. 

To realize this general setting from an implementation side, we use the concept of primitive stamps \cite{Melgoza-Vazquez_2017aa}. The primitive stamps are the local contributions of elements that are part of the equation system. For example, a resistor in an electric circuit is connected to two nodes and will only contribute to the corresponding DOFs of the nodes. Analogously, the reluctivity matrix of a magnetic field is only associated to the magnetic vector potential in the $A$-formulation. The primitive contributions of all system elements only need to be written at the correct indices to assembly the full system. 
This way, it is not necessary to predefine a (possibly restrictive) matrix structure beforehand. The code may also be extended with new functionality without influencing previous implementations.

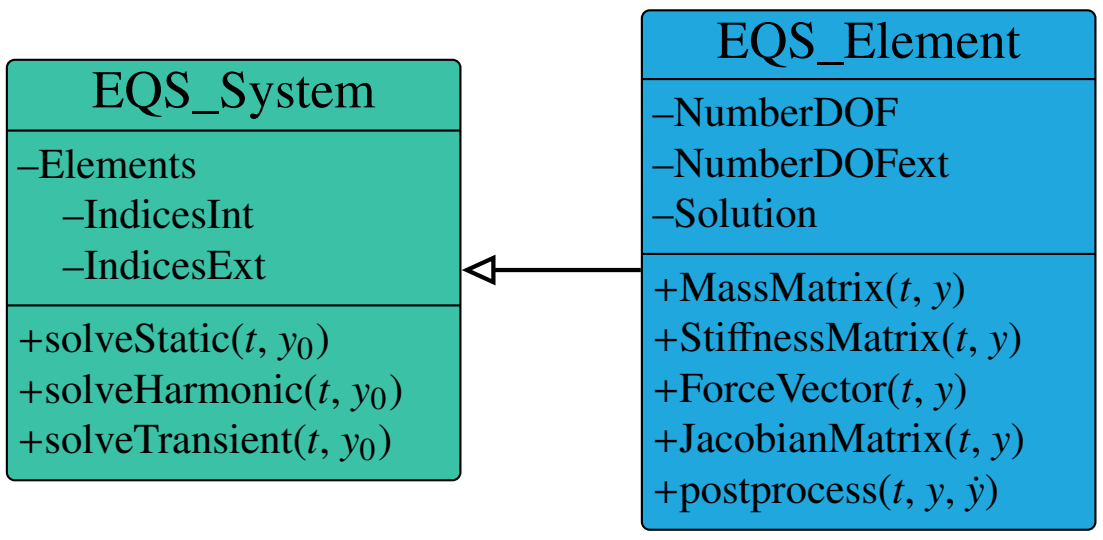
\begin{figure}[t]
	\centering

\tikzset{
	arrow/.style={
		->,
		line width=0.5pt,
		-{Triangle[length=2.25mm,open]},
		thick,
		inner sep=1pt,
	}
}

\newcommand{\ElementNode}[3]{%
	\node[
	draw,
	rectangle,
	rounded corners=2pt,
	inner sep=0.5pt,
	fill opacity=0.9,
	text opacity=1,
	anchor=west,
	align=center,
	#3
	] (#1) {#2};
}

\newcommand{\ElementNodeSplit}[4]{%
	\node[
	draw,
	rectangle,
	rounded corners=1.5pt,
	inner sep=0.25pt,
	fill opacity=0.9,
	text opacity=1,
	shape=rectangle split,
	rectangle split parts=2,
	anchor=west,
	align=center,
	#4
	] (#1) {#2 \nodepart{second} #3};
}

\newcommand{\ElementNodeSplitThree}[5]{%
	\node[
	rectangle split, rectangle split parts=3,draw,rectangle split part align={center, left, left},
	rounded corners=1.5pt,
	inner sep=0.25pt,
	fill opacity=0.9,
	text opacity=1,
	anchor=west,
	#5
	] (#1) {#2 \nodepart{second} #3 \nodepart{third} #4};
}

\newcommand{\LeftRightArrow}[2]{%
	\draw[arrow, rounded corners=1.5pt]
	let
	\p1 = (#1),
	\p2 = (#2),
	\p3 = ($(#1)!0.5!(#2)$)
	in
	(\p1)
	-- (\x3,\y1)
	-- (\x3,\y2)
	-- (\p2);
}

\newcommand{\TopDownArrow}[2]{%
	\draw[arrow, rounded corners=2pt]
	let
	\p1 = (#1),
	\p2 = (#2),
	\p3 = ($(#1)!0.5!(#2)$)
	in
	(\p1)
	-- (\x1,\y3)
	-- (\x2,\yy)
	-- (\p2);
}

\newcommand{\DirectArrow}[2]{%
	\draw[arrow, rounded corners=1pt]
	let
	\p1 = (#1),
	\p2 = (#2)
	in
	(\p1)-- (\p2);
}

\begin{tikzpicture}
	\newcommand{\colOne}{TUDa-3a}
	\newcommand{\colTwo}{TUDa-2a}
	
	\newcommand{\xOne}{3.5}
	
	\renewcommand{\arraystretch}{1}
	
	\ElementNodeSplitThree{System}{EQS\_System}
	{\footnotesize \begin{tabular}{@{}l@{}}
			--Elements \\
			\hspace{0.3cm}--IndicesInt\\
			\hspace{0.3cm}--IndicesExt
	\end{tabular}}
	{\footnotesize \begin{tabular}{@{}l@{}}
			+solveStatic($t$, $y_0$) \\
			+solveHarmonic($t$, $y_0$) \\
			+solveTransient($t$, $y_0$) 
	\end{tabular}}{fill=\colOne, at={(0,0)}, minimum width=3cm,minimum height=0.5cm,inner sep=2pt}
	
	\ElementNodeSplitThree{Element}{EQS\_Element}
	{\footnotesize \begin{tabular}{@{}l@{}}
			--NumberDOF \\
			--NumberDOFext \\
			--Solution
	\end{tabular}}
	{\footnotesize \begin{tabular}{@{}l@{}}
			+MassMatrix($t$, $y$)\\
			+StiffnessMatrix($t$, $y$)\\
			+ForceVector($t$, $y$)\\
			+JacobianMatrix($t$, $y$)\\
			+postprocess($t$, $y$, $\dot{y}$)\\
	\end{tabular}}{fill=\colTwo, at={(1.2*\xOne,0)}, minimum width=3cm,minimum height=0.5cm,inner sep=2pt}
	
	\DirectArrow{Element.west}{System.east}
	
\end{tikzpicture}

	\caption{Schematic structuring of an equation system with equation elements. The \texttt{EQS\_Element} class generally defines the methods that a system expects, such as the matrices in \eqref{eq:Software:StateEq}. The \texttt{EQS\_System} class keeps track of the indices of the equation elements and provides general methods for solving.}
	\label{sec:Software:Classes}
\end{figure}
Two classes are provided that enable this concept in MATLAB, see \cref{sec:Software:Classes}. The \texttt{EQS\_Element} class states the very basic variables and methods an element must provide. These include the number of DOFs which are distinguished between internal and external ones. This allows coupling elements (such as a conductor that connects field and circuit) to write off-diagonal entries at the elements they connect. Further, the matrices from~\eqref{eq:Software:StateEq} must be defined in addition to the Jacobi matrix for efficient nonlinear solves. The postprocessing is performed locally and values are stored in a Solution \texttt{struct}. 

On a system level, the \texttt{EQS\_System} class keeps track of the connected elements and provides functions for solving the matrix system. When a new element is added, the system assigns local indices to it and searches the indices of its external dependencies. Furthermore, \texttt{EQS\_System} inherits from \texttt{EQS\_Element}, i.e., each equation system can be used as element again. This allows for a clear hierarchy, as later shown in the examples. On a system level, the matrices are defined by assembling the elements at their corresponding indices. This is schematically shown in \cref{alg:Stiffness} using the stiffness matrix as example. The real implementation further distinguishes between linear and nonlinear components (or constant and non-constant contributions) for efficiency reasons. This is omitted here for the sake of simplicity. The code itself is rather verbose and optimized for readability, following the principle of self-documentation. However, it remains performant due to extensive use of vectorization. The preferred coding style is \mbox{CamelCase}.
\begin{algorithm}[t]
	\DontPrintSemicolon
	\SetCustomAlgoRuledWidth{0.95\textwidth} 
	\Fn{$\StiffMat$ = StiffnessMatrix(t, $\StateVec$)}{
		\ForEach{Element $\in$ Elements}{
			$\idxEl$ = Element.index\;
			$\StateVec_\mathrm{el}$ = $\StateVec$($\idxEl$)\;
			$\StiffMat_\mathrm{el}$ = Element.StiffnessMatrix(t, $\StateVec_\mathrm{el}$)\;
			$\StiffMat$($\idxEl$,$\idxEl$) = $\StiffMat$($\idxEl$,$\idxEl$) + $\StiffMat_\mathrm{el}$\;
		}
	}
	\caption{Schematic implementation of the stiffness matrix on a system level. Each element stiffness matrix is assembled with its local dependencies and written at the indices on a system level.}
	\label{alg:Stiffness}
\end{algorithm}

Overall, the existing code can be easily reused and extended without compromising performance. The modular approach is conceptually simple yet general and flexible. One could, for example, define a motor comprising a rotor-stator coupled FE rotor and IGA stator, which are in turn coupled to MNA and MLA circuits, respectively. 

\subsection{Boundary Conditions}
\label{sec:Software:BoundaryConditions}
\noindent
Boundary conditions are implemented using a general elimination approach based on Lagrange multipliers. The unknowns $\StateVec \in \mathbb{R}^{n_\dof}$ are assumed to be constrained by $n_\remove$ conditions through
\begin{equation}
	\CondMat\StateVec = \condVec(t),
	\label{eq:Software:BC:Conditions}
\end{equation}
where $\CondMat \in \mathbb{R}^{n_\remove\times n_\dof}$ is the condition matrix and $\condVec(t) \in \mathbb{R}^{n_\remove}$ the corresponding (possibly time-varying) vector.\footnote{The basic idea and notation originate from \cite{Hoepffner_2007aa}. Be aware that it is not a peer-reviewed article and the derivations are incomplete.} We further distinguish between \textit{keep} DOFs $\StateVec_{\keep}$ and \textit{remove} DOFs $\StateVec_{\remove}$. 
The original Lagrange system will result in the saddle point problem
\begin{align}
	\begin{bmatrix}
		\MassMat_{\keep\keep} & \MassMat_{\keep\remove} & \mathbf{0}\\
		\MassMat_{\remove\keep} & \MassMat_{\remove\remove} & \mathbf{0}\\
		\mathbf{0} & \mathbf{0} & \mathbf{0}
	\end{bmatrix}
	\begin{bmatrix}
		\dot{\StateVec}_{\keep}\\
		\dot{\StateVec}_{\remove}\\
		\dot{\lagrVec}
	\end{bmatrix} +
	\begin{bmatrix}
		\StiffMat_{\keep\keep} & \StiffMat_{\keep\remove} & \CondMat_{\keep}^{\top }\\
		\StiffMat_{\remove\keep} & \StiffMat_{\remove\remove} & \CondMat_{\remove}^{\top }\\
		\CondMat_{\keep} & \CondMat_{\remove} & \mathbf{0}
	\end{bmatrix}
	\begin{bmatrix}
		\StateVec_{\keep} \\
		\StateVec_{\remove} \\
		\lagrVec
	\end{bmatrix} +
	\begin{bmatrix}
		\rhsVec_{\keep}\\
		\rhsVec_{\remove}\\
		-\condVec
	\end{bmatrix} & =
	\begin{bmatrix}
		\mathbf{0} \\
		\mathbf{0} \\
		\mathbf{0}
	\end{bmatrix}
	\label{eq:Software:BC:Lagrange}
\end{align}
by enforcing \eqref{eq:Software:BC:Conditions} via the Lagrange multipliers $\lagrVec \in \mathbb{R}^{n_\remove}$. The downside of \eqref{eq:Software:BC:Lagrange} is that the number of DOFs is increased and the mass matrix will be singular. A more convenient formulation is found by solving the third row of \eqref{eq:Software:BC:Lagrange} for $\StateVec_{\remove}$ with
\begin{align}
	\StateVec_{\remove} & =\underbrace{-\CondMat_{\remove}^{-1}\CondMat_{\keep}}_{:=\GiveMatrix}\StateVec_{\keep} +\underbrace{\CondMat_{\remove}^{-1}}_{:=\HMatrix}\condVec
	\label{eq:numerics:boundaryConditions:BC4}
\end{align}
by introducing the matrices $\GiveMatrix \in \mathbb{R}^{n_\remove \times n_\keep}$ and $\HMatrix \in \mathbb{R}^{n_\remove \times n_\remove}$. The matrix $\GiveMatrix$ \textit{gives} the constrained DOFs in terms of the ones we keep, whereas the matrix $\HMatrix$ incorporates non-\textit{homogeneous} contributions \cite{Hoepffner_2007aa}. 
A reduced matrix system which only depends on $\StateVec_\keep$ is obtained by substituting \eqref{eq:numerics:boundaryConditions:BC4} into the second row of \eqref{eq:Software:BC:Lagrange} to also get an explicit expression for $\lagrVec$, and inserting both into the first row. Finally, this results in the reduced equation system
\begin{align}
	\MassMat_\red \StateVecDer_\keep + \StiffMat_\red \StateVec_\keep + \rhsVec_\red & = \mathbf{0}
	\label{eq:numerics:boundaryConditions:BC6}
\end{align}
which the reduced matrices defined as 
\begin{align}
	\MassMat_{\red} & =
	\MassMat_{\keep\keep} +\MassMat_{\keep\remove}\GiveMatrix +\GiveMatrix^{\top }\MassMat_{\remove\keep} +\GiveMatrix^{\top }\MassMat_{\remove\remove}\GiveMatrix, \label{eq:numerics:boundaryConditions:Mred} \\
	\StiffMat_{\red} & =
	\StiffMat_{\keep\keep} +\StiffMat_{\keep\remove}\GiveMatrix +\GiveMatrix^{\top }\StiffMat_{\remove\keep} + \GiveMatrix^{\top}\StiffMat_{\remove\remove}\GiveMatrix, \label{eq:numerics:boundaryConditions:Kred} \\
	\rhsVec_{\red} & =\rhsVec_{\keep} +\GiveMatrix^{\top }\rhsVec_{\remove} +\left(\StiffMat_{\keep\remove} + \GiveMatrix^{\top}\StiffMat_{\remove\remove}\right)\HMatrix\condVec +\GiveMatrix^{\top }\MassMat_{\remove\remove}\HMatrix\dot{\condVec}. \label{eq:numerics:boundaryConditions:fred}
\end{align}
This approach decreases the overall number of DOFs and preserves both symmetry and positive-definiteness of the system matrices. It can be interpreted as a generalized elimination approach that allows for interdependencies between the DOFs we keep and remove. Moreover, the procedure fits very well into the modular object-oriented approach as boundary conditions may be locally defined for each type. 

For example, a homogeneous Dirichlet condition for interpolatory FE basis functions could be expressed with
\NewColumnType{W}{Q[c, wd=0.35cm]}
\begin{align*}
	\CondMat &= \left[ \begin{tblr}{
			colspec = {WW},
			column{1} = {bg=TUDa-3b},
			column{2} = {bg=TUDa-7b},
			colsep = 2pt,
			baseline = m,
			stretch = 0.01,
		}
		\CondMat_\keep  & \CondMat_\remove
	\end{tblr} \right] = 
	\left[ \begin{tblr}{
			colspec = {WWWWWWWWWWW},
			column{1,2,3,4,5,6,7} = {bg=TUDa-3b},
			column{8,9,10,11} = {bg=TUDa-7b},
			colsep = 2pt,
			baseline = m,
			stretch = 0.01,
		}
		0  & 0  & 0  & 0  & 0  &  \cdots & 0  & 1  & 0  & 0  & 0  \\
		0  & 0  & 0  & 0  & 0  &  \cdots & 0  & 0  & 1  & 0  & 0  \\
		0  & 0  & 0  & 0  & 0  &  \cdots & 0  & 0  & 0  & 1  & 0  \\
		0  & 0  & 0  & 0  & 0  &  \cdots & 0  & 0  & 0  & 0  & 1 
	\end{tblr} \right] 
\end{align*}
and $\mathbf{b} = \mathbf{0}$. Since $\GiveMatrix=\Zero$, this coincides with the classical elimination approach in this case. For a general Dirichlet condition, the matrices can be obtained by a $L_2$ projection on the Dirichlet boundary $\Gamma_\mathrm{d}$ with
\begin{align}
	(\CondMat_{\remove})_{ij} &= \myIntSpace{\Gamma_\mathrm{d}}{}{N_i N_j}{\Gamma} & (\textbf{b})_i &= \myIntSpace{\Gamma_\mathrm{d}}{}{N_i \State_\mathrm{d}}{\Gamma},
\end{align}
where $N_i$ are the basis functions and $y_\mathrm{d}$ is the prescribed (space and time dependent) value.

A periodic constraint for boundaries with the same discretization is achieved with
\begin{align*}
	\CondMat &= \left[ \begin{tblr}{
			colspec = {WW},
			column{1} = {bg=TUDa-3b},
			column{2} = {bg=TUDa-7b},
			colsep = 2pt,
			baseline = m,
			stretch = 0.01,
		}
		\CondMat_\keep  & \CondMat_\remove
	\end{tblr} \right] = 
	\left[ \begin{tblr}{
			colspec = {WWWWWWWWWWWW},
			column{1,2,3,4,5,6,7} = {bg=TUDa-3b},
			column{8,9,10,11} = {bg=TUDa-7b},
			colsep = 2pt,
			baseline = m,
			stretch = 0.01,
		}
		1  & 0  & 0  & 0  & 0  &  \cdots & 0  & -1  & 0  & 0  & 0  \\
		0  & 1  & 0  & 0  & 0  &  \cdots & 0  & 0  & -1  & 0  & 0  \\
		0  & 0  & 1  & 0  & 0  &  \cdots & 0  & 0  & 0  & -1  & 0  \\
		0  & 0  & 0  & 1  & 0  &  \cdots & 0  & 0  & 0  & 0  & -1 
	\end{tblr} \right] 
\end{align*}
and $\mathbf{b} = \mathbf{0}$. Analogously, all typical boundary conditions, such as antiperiodic, floating, rotational symmetry, etc. are predefined like this in the framework.\footnote{Note that Neumann and Robin conditions are not included here because they do not remove DOFs. From an implementation perspective, they are interpreted as excitation rather than a boundary condition.} New conditions may be introduced without influencing prior implementations. Since the boundary conditions are assumed to not overlap, the matrices for $\GiveMatrix$, $\HMatrix$, and $\condVec$ are locally defined and assembled on a system level by stacking at the corresponding indices, e.g.,
\begin{align*}
	\mathbf{G} & =\begin{bmatrix}
		\mathbf{G}^{( 1)} & \mathbf{0}\\
		\mathbf{0} & \mathbf{G}^{( 2)}
	\end{bmatrix} & \mathbf{H} & =\begin{bmatrix}
		\mathbf{H}^{( 1)} & \mathbf{0} \\
		\mathbf{0} & \mathbf{H}^{( 2)}
	\end{bmatrix} & \mathbf{b} & =\begin{bmatrix}
		\mathbf{b}^{( 1)}\\
		\mathbf{b}^{( 2)}
	\end{bmatrix}
\end{align*}
for two boundary conditions. This way, the primitive contributions of the elements may be defined independently of the specific simulation setting and the boundary conditions are correctly included later on a system level.

\subsection{Solvers}
\label{sec:Software:Solvers}
\noindent
The \texttt{EQS\_System} class provides three different solvers which are implemented on an abstract level. First, a \textbf{static} Newton solver with adaptive line search allows standard nonlinear systems to be solved. It is possible to provide an initial solution guess to reduce computation time, e.g., when a PMSM is solved for different rotation angles. 

Second, a general implementation of Harmonic Balance \cite[Ch.~7.7.3]{Deuflhard_2004aa} is provided for \textbf{(multi-)harmonic} solutions of periodic problems. The fundamental frequency can be set individually for different equation systems, which makes the method also viable for induction motors. Nonlinearities are automatically considered, so no special averaging rules are needed for that. 

Third, \textbf{transient} solves can be performed with various time-stepping methods. For example, MATLAB's predefined time integrators can be used, such as \texttt{ode15s}, since \eqref{eq:Software:StateEq} is already written in the required format. However, we have observed that these integrators may fail for systems that are nonlinear or have algebraic constraints. It is assumed that this is caused by the simplified Newton within the integrators. Therefore, custom implementations with exact Newton for the implicit Euler method and trapezoidal rule are provided, which may be used in an analogous style to the MATLAB integrators.

\section{Illustrative Examples}
\label{sec:Examples}
\noindent
We have selected five examples to demonstrate some possible applications of AMIGA. First, a simple rectifier circuit is analyzed in \cref{sec:Examples:Circuit} to clarify the basic code structure. The complexity is further increased in \cref{sec:Examples:Trafo} by simulating a field-circuit coupled transformer. In 
\cref{sec:Examples:PMSM}, a PMSM model is characterized and compared to measurements. Analogous steps are performed for an Induction Machine (IM) in \cref{sec:Examples:IM}. Finally, \cref{sec:Examples:DriveCycle} extends the PMSM model by simulating a transient drive cycle including control logic.

\subsection{Rectifier Circuit}
\label{sec:Examples:Circuit}
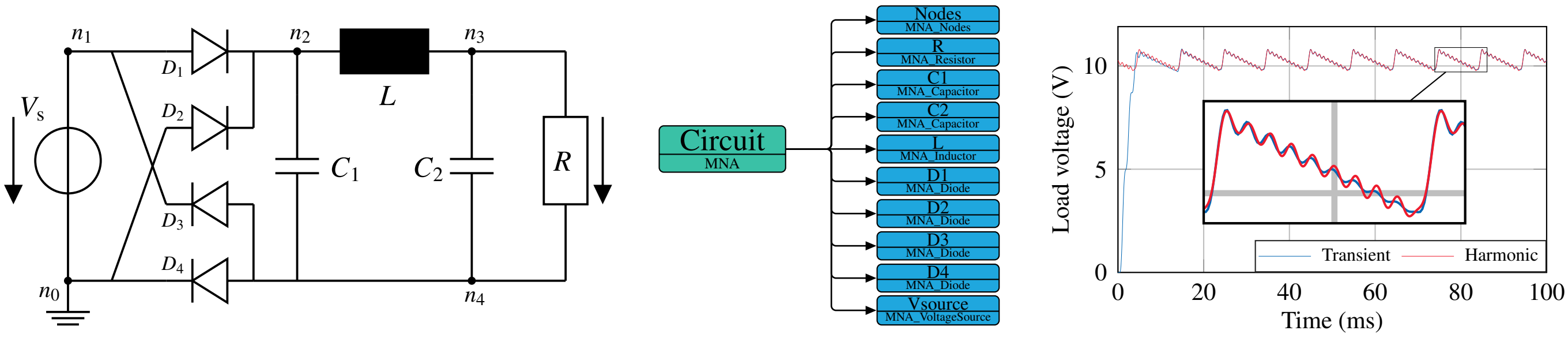
\begin{figure*}[t!]
	\captionsetup[subfigure]{justification=centering}
	\begin{subfigure}[B]{0.37\textwidth}
		\centering
		\scalebox{0.95}{
			\tikzset{every picture/.style={line width=0.75pt}} 

\begin{tikzpicture}[x=0.75pt,y=0.75pt,yscale=-1,xscale=1]
	
	\draw  [fill={rgb, 255:red, 0; green, 0; blue, 0 }  ,fill opacity=1 ] (225,20) -- (265,20) -- (265,40) -- (225,40) -- cycle ;
	\draw   (318,60) -- (338,60) -- (338,100) -- (318,100) -- cycle ;
	\draw    (205,30) -- (185,30) ;
	\draw [shift={(205,30)}, rotate = 180] [color={rgb, 255:red, 0; green, 0; blue, 0 }  ][fill={rgb, 255:red, 0; green, 0; blue, 0 }  ][line width=0.75]      (0, 0) circle [x radius= 1.34, y radius= 1.34]   ;
	\draw    (110,149.29) -- (90,149.29) ;
	\draw    (107.5,152.14) -- (92.5,152.14) ;
	\draw    (105,155) -- (95,155) ;
	\draw    (100,149.29) -- (100,135) ;
	
	\draw    (185,30) -- (185,65) ;
	\draw   (85,80) .. controls (85,71.72) and (91.72,65) .. (100,65) .. controls (108.28,65) and (115,71.72) .. (115,80) .. controls (115,88.28) and (108.28,95) .. (100,95) .. controls (91.72,95) and (85,88.28) .. (85,80) -- cycle ;
	\draw    (100,95) -- (100,65) ;
	\draw    (145,30) -- (100,30) ;
	\draw    (100,30) -- (100,65) ;
	\draw [shift={(100,30)}, rotate = 90] [color={rgb, 255:red, 0; green, 0; blue, 0 }  ][fill={rgb, 255:red, 0; green, 0; blue, 0 }  ][line width=0.75]      (0, 0) circle [x radius= 1.34, y radius= 1.34]   ;
	\draw   (157,20) -- (173,30) -- (157,40) -- (157,20) -- cycle (145,30) -- (157,30) (173,20) -- (173,40) (173,30) -- (185,30) ;
	\draw    (328,30) -- (328,60) ;
	\draw    (145,135) -- (100,135) ;
	\draw [shift={(100,135)}, rotate = 180] [color={rgb, 255:red, 0; green, 0; blue, 0 }  ][fill={rgb, 255:red, 0; green, 0; blue, 0 }  ][line width=0.75]      (0, 0) circle [x radius= 1.34, y radius= 1.34]   ;
	\draw    (75,60) -- (75,97) ;
	\draw [shift={(75,100)}, rotate = 270] [fill={rgb, 255:red, 0; green, 0; blue, 0 }  ][line width=0.08]  [draw opacity=0] (8.93,-4.29) -- (0,0) -- (8.93,4.29) -- cycle    ;
	\draw    (345,60) -- (345,97) ;
	\draw [shift={(345,100)}, rotate = 270] [fill={rgb, 255:red, 0; green, 0; blue, 0 }  ][line width=0.08]  [draw opacity=0] (8.93,-4.29) -- (0,0) -- (8.93,4.29) -- cycle    ;
	\draw   (157,55) -- (173,65) -- (157,75) -- (157,55) -- cycle (145,65) -- (157,65) (173,55) -- (173,75) (173,65) -- (185,65) ;
	\draw   (173,90) -- (157,100) -- (173,110) -- (173,90) -- cycle (185,100) -- (173,100) (157,90) -- (157,110) (157,100) -- (145,100) ;
	\draw   (173,125) -- (157,135) -- (173,145) -- (173,125) -- cycle (185,135) -- (173,135) (157,125) -- (157,145) (157,135) -- (145,135) ;
	\draw    (100,95) -- (100,135) ;
	\draw    (145,65) -- (120,135) ;
	\draw    (120,30) -- (145,100) ;
	\draw    (225,30) -- (205,30) ;
	\draw    (185,100) -- (185,135) ;
	\draw    (285,30) -- (265,30) ;
	\draw [shift={(285,30)}, rotate = 180] [color={rgb, 255:red, 0; green, 0; blue, 0 }  ][fill={rgb, 255:red, 0; green, 0; blue, 0 }  ][line width=0.75]      (0, 0) circle [x radius= 1.34, y radius= 1.34]   ;
	\draw    (328,30) -- (285,30) ;
	\draw    (328,100) -- (328,135) ;
	\draw    (285,135) -- (185,135) ;
	\draw [shift={(285,135)}, rotate = 180] [color={rgb, 255:red, 0; green, 0; blue, 0 }  ][fill={rgb, 255:red, 0; green, 0; blue, 0 }  ][line width=0.75]      (0, 0) circle [x radius= 1.34, y radius= 1.34]   ;
	\draw   (285,50) -- (285,79.25) (295,85.75) -- (275,85.75) (295,79.25) -- (275,79.25) (285,85.75) -- (285,115) ;
	\draw    (328,135) -- (285,135) ;
	\draw    (285,50) -- (285,30) ;
	\draw    (285,135) -- (285,115) ;
	\draw   (205,50) -- (205,79.25) (215,85.75) -- (195,85.75) (215,79.25) -- (195,79.25) (205,85.75) -- (205,115) ;
	\draw    (205,50) -- (205,30) ;
	\draw    (205,135) -- (205,115) ;
	
	\draw (76,49.4) node [anchor=north west][inner sep=0.75pt]    {$V_{\mathrm{s}}$};
	\draw (106.76,22.96) node  [font=\footnotesize]  {$n_{1}$};
	\draw (91.76,140.96) node  [font=\footnotesize]  {$n_{0}$};
	\draw (206.76,22.96) node  [font=\footnotesize]  {$n_{2}$};
	\draw (265.5,84) node  [font=\normalsize]  {$C_{2}$};
	\draw (321,74.4) node [anchor=north west][inner sep=0.75pt]    {$R$};
	\draw (286.76,22.96) node  [font=\footnotesize]  {$n_{3}$};
	\draw (148.23,37.83) node  [font=\scriptsize]  {$D_{1}$};
	\draw (148.23,57.83) node  [font=\scriptsize]  {$D_{2}$};
	\draw (148.23,127.83) node  [font=\scriptsize]  {$D_{4}$};
	\draw (148.23,107.83) node  [font=\scriptsize]  {$D_{3}$};
	\draw (227.5,84) node  [font=\normalsize]  {$C_{1}$};
	\draw (246.23,50.2) node    {$L$};
	\draw (286.76,142.96) node  [font=\footnotesize]  {$n_{4}$};

\end{tikzpicture}
		}
		\caption{Simple rectifier circuit.}
		\label{fig:examples:circuit:geometry}
	\end{subfigure}
	\hfill
	\begin{subfigure}[B]{0.25\textwidth}
		\centering
		\scalebox{1}{
\tikzset{
	arrow/.style={
		->,
		line width=0.5pt,
		-{Triangle[length=1.25mm,width=1mm]},
	}
}

\newcommand{\ElementNode}[3]{%
	\node[
	draw,
	rectangle,
	rounded corners=2pt,
	inner sep=0.5pt,
	fill opacity=0.9,
	text opacity=1,
	anchor=west,
	align=center,
	#3
	] (#1) {#2};
}

\newcommand{\ElementNodeSplit}[4]{%
	\node[
	draw,
	rectangle,
	rounded corners=1.5pt,
	inner sep=0.25pt,
	fill opacity=0.9,
	text opacity=1,
	shape=rectangle split,
	rectangle split parts=2,
	anchor=west,
	align=center,
	#4
	] (#1) {#2 \nodepart{second} #3};
}

\newcommand{\LeftRightArrow}[2]{%
	\draw[arrow, rounded corners=1.5pt]
	let
	\p1 = (#1),
	\p2 = (#2),
	\p3 = ($(#1)!0.5!(#2)$)
	in
	(\p1)
	-- (\x3,\y1)
	-- (\x3,\y2)
	-- (\p2);
}

\newcommand{\TopDownArrow}[2]{%
	\draw[arrow, rounded corners=2pt]
	let
	\p1 = (#1),
	\p2 = (#2),
	\p3 = ($(#1)!0.5!(#2)$)
	in
	(\p1)
	-- (\x1,\y3)
	-- (\x2,\yy)
	-- (\p2);
}

\newcommand{\DirectArrow}[2]{%
	\draw[arrow, rounded corners=1pt]
	let
	\p1 = (#1),
	\p2 = (#2)
	in
	(\p1)-- (\p2);
}

\begin{tikzpicture}
	\newcommand{\colOne}{TUDa-3a}
	\newcommand{\colTwo}{TUDa-2a}
	
	\newcommand{\xOne}{2.5}
	\newcommand{\xTwo}{4.5}
	\newcommand{\yOne}{0.37}
	
	\newcommand{\ttiny}{\fontsize{4}{4}\selectfont}
	\newcommand{\ssize}{\fontsize{6}{6}\selectfont}

	\ElementNodeSplit{Circuit}{Circuit}{\tiny MNA}{fill=\colOne, at={(0,-4*\yOne)}, minimum width=1.45cm,minimum height=0.5cm,inner sep=1pt}

	\ElementNodeSplit{Nodes}{Nodes}{\ttiny MNA\_Nodes}{fill=\colTwo, at={(\xOne,-0*\yOne)}, minimum width=1.4cm,minimum height=0.45cm,font=\ssize}
	\ElementNodeSplit{R}{R}{\ttiny MNA\_Resistor}{fill=\colTwo, at={(\xOne,-1*\yOne)}, minimum width=1.4cm,minimum height=0.45cm,font=\ssize}
	\ElementNodeSplit{C1}{C1}{\ttiny MNA\_Capacitor}{fill=\colTwo, at={(\xOne,-2*\yOne)}, minimum width=1.4cm,minimum height=0.45cm,font=\ssize}
	\ElementNodeSplit{C2}{C2}{\ttiny MNA\_Capacitor}{fill=\colTwo, at={(\xOne,-3*\yOne)}, minimum width=1.4cm,minimum height=0.45cm,font=\ssize}
	\ElementNodeSplit{L}{L}{\ttiny MNA\_Inductor}{fill=\colTwo, at={(\xOne,-4*\yOne)}, minimum width=1.4cm,minimum height=0.45cm,font=\ssize}
	\ElementNodeSplit{D1}{D1}{\ttiny MNA\_Diode}{fill=\colTwo, at={(\xOne,-5*\yOne)}, minimum width=1.4cm,minimum height=0.45cm,font=\ssize}
	\ElementNodeSplit{D2}{D2}{\ttiny MNA\_Diode}{fill=\colTwo, at={(\xOne,-6*\yOne)}, minimum width=1.4cm,minimum height=0.45cm,font=\ssize}
	\ElementNodeSplit{D3}{D3}{\ttiny MNA\_Diode}{fill=\colTwo, at={(\xOne,-7*\yOne)}, minimum width=1.4cm,minimum height=0.45cm,font=\ssize}
	\ElementNodeSplit{D4}{D4}{\ttiny MNA\_Diode}{fill=\colTwo, at={(\xOne,-8*\yOne)}, minimum width=1.4cm,minimum height=0.45cm,font=\ssize}
	\ElementNodeSplit{Vsource}{Vsource}{\ttiny MNA\_VoltageSource}{fill=\colTwo, at={(\xOne,-9*\yOne)}, minimum width=1.4cm,minimum height=0.45cm,font=\ssize}

	\LeftRightArrow{Circuit.east}{Nodes.west}
	\LeftRightArrow{Circuit.east}{R.west}
	\LeftRightArrow{Circuit.east}{C1.west}
	\LeftRightArrow{Circuit.east}{C2.west}
	\DirectArrow{Circuit.east}{L.west}
	\LeftRightArrow{Circuit.east}{D1.west}
	\LeftRightArrow{Circuit.east}{D2.west}
	\LeftRightArrow{Circuit.east}{D3.west}
	\LeftRightArrow{Circuit.east}{D4.west}
	\LeftRightArrow{Circuit.east}{Vsource.west}
%
%
%
%
%
%
%
%
%

\end{tikzpicture}
		}
		\caption{Schematic equation system for the circuit.}
		\label{fig:examples:circuit:schematic}%
	\end{subfigure}
	\hfill
	\begin{subfigure}[B]{0.35\textwidth}
		\centering
		\begin{tikzpicture}[spy using outlines=	{rectangle, magnification=5, connect spies}]
	\pgfplotsset{every axis/.append style={font=\footnotesize}}
	\begin{axis}[%
		width=6.5cm,
		height=4.4cm,
		scale only axis=false,
		xmin=0,
		xmax=100,
		xlabel={Time (ms)},
		ylabel = {Load voltage (V)},
		ymin=0,
		xlabel style={yshift=0.2cm},
		ylabel style={yshift=-0.6cm},
		xmajorgrids,
		ymajorgrids,
		legend columns=2,
		legend style={at={(1.0,0.0)}, anchor=south east, legend cell align=left, align=left, draw=white!15!black, nodes={scale=0.75}, column sep=2pt,inner sep=1pt},
		]
		\addplot [color=TUDa-1b, line width=0.15pt]
		table[x expr=\thisrow{Time}*1000,y=Voltage,col sep=comma] {images/circuit/rectifier_transient.txt};
		\addlegendentry{Transient}
		
		\addplot [color=TUDa-9b, line width=0.15pt]
		table[x expr=\thisrow{Time}*1000,y=Voltage,col sep=comma] {images/circuit/rectifier_harmonic.txt};
		\addlegendentry{Harmonic}
		
		\coordinate (spypoint) at (axis cs:80, 10.3);
		\coordinate (magnifyglass) at (rel axis cs:0.2,0.2);
	\end{axis}
	
	\spy [black, width=3cm, height=1.4cm] on (spypoint) in node[fill=white,anchor=south west] at (magnifyglass);
	
\end{tikzpicture}%
%
		\vspace{-0.2cm}
		\caption{Comparison of transient and harmonic load voltages.}
		\label{fig:examples:circuit:voltage}%
	\end{subfigure}
	\caption{Circuit definition, schematic representation, and results for the rectifier circuit example. First, the individual circuit elements are defined. They are then added to a common system structure. After using a solver, the postprocessing is automatically performed for all system elements.}
	\label{fig:examples:circuit}%
\end{figure*}
\noindent
Let us start with a small electric circuit example to demonstrate the usage of AMIGA. We want to simulate the rectifier circuit from \cref{fig:examples:circuit:geometry} with MNA, which is based on Kirchhoff's current law. 
The circuit consists of five nodes and nine connected elements. The system unknowns in MNA are the nodal potentials and currents through voltage sources and inductors. Following the steps in \cref{lst:circuit}, we start by creating a \texttt{MNA} object. It inherits from \texttt{EQS\_System} and automatically keeps track of the circuit nodes. We continue in lines 4--14 by creating the circuit elements for voltage source, capacitors, diodes, and inductor with the values of $V_\mathrm{s}(t) = \SI{12}{\volt}\sin(100\pi t)$, $R=\SI{1000}{\ohm}$, $C=\SI{50}{\micro\farad}$, and $L=\SI{1}{\milli\henry}$. The circuit elements locally define the contributions to the equation system of the circuit, see \cite{Melgoza-Vazquez_2017aa}. The diodes are nonlinear and use the Shockley model \cite{Shockley_1949aa}. After having defined the elements, they are added to the circuit solver at the specified nodes from lines 16--24. The circuit is now as schematically shown in \cref{fig:examples:circuit:schematic}. The \texttt{MNA\_Nodes} object is by default part of a \texttt{MNA} object and enforces a Dirichlet condition on the lowest node number to represent the ground node. 

The circuit is now defined and can be solved with the predefined solvers. This is done first transiently in lines 26--28 using the custom \texttt{odeIE\_sys} integrator, which implements the implicit Euler and directly accesses the \texttt{EQS\_System} methods for efficiency. The postprocess is automatically triggered after solving, so the solution of each element can directly be observed. After specifying the fundamental frequency, the circuit is solved harmonically in line 32 using the first 25 frequencies. The harmonic solver is based on a discrete Fourier transform, which is why the number of samples is specified.

The voltage drop at the load resistor is compared for the transient and harmonic solution in \cref{fig:examples:circuit:voltage}. The transient solution starts from homogeneous initial conditions, so there is a short ramp-up phase until the steady state is reached. The harmonic solution directly describes the steady-state behavior. After the initial phase, transient and harmonic voltages are very similar. The only difference is that the transient solution is slightly damped by the implicit Euler method.

Note that AMIGA always expects transient signals (i.e. using \textbf{peak} values) regardless of the solver type. The harmonic solver automatically transforms time signals into the frequency domain. The postprocessing also reconstructs the instantaneous values over time. Thus, if average quantities are of interest, the solution can simply be time-averaged.

\begin{lstlisting}[label=lst:circuit,caption=Rectifier circuit example.]
	%% Create Circuit
	Circuit = MNA();
	% Element definition
	sinwave = @(t, V, f, phi) V* sin(2*pi*f*t + phi);
	V0 = 12; f0 = 50;
	Vsource = MNA_VoltageSource(@(t) sinwave(t, V0, f0, 0));
	R = MNA_Resistor(1000);
	C1 = MNA_Capacitor(50e-6);
	C2 = MNA_Capacitor(50e-6);
	D1 = MNA_Diode();
	D2 = MNA_Diode();
	D3 = MNA_Diode();
	D4 = MNA_Diode();
	L = MNA_Inductor(1e-3);
	% Add elements to circuit solver
	Circuit.addElement(Vsource, [1,0]);
	Circuit.addElement(R, [3,4]);
	Circuit.addElement(C1, [2,4]);
	Circuit.addElement(C2, [3,4]);
	Circuit.addElement(L, [2,3]); 
	Circuit.addElement(D1, [1,2]); 
	Circuit.addElement(D2, [0,2]); 
	Circuit.addElement(D3, [4,1]); 
	Circuit.addElement(D4, [4,0]); 
	%% Transient Solve
	tSpan = [0, 0.1];
	opts.Step = 1e-5;
	Circuit.solveTransient(tSpan, [], @odeIE_sys, opts);
	R.plotSolution();
	%% Harmonic Solve
	Circuit.setFundamentalFrequency(f0);
	Circuit.solveHarmonic("HarmonicsCos", 0:25, "HarmonicsSin", 1:25, "NumberSamples", 100);
	R.plotSolution();
\end{lstlisting}

\begin{figure*}[t!]
	\captionsetup[subfigure]{justification=centering}
	\begin{subfigure}[B]{0.30\textwidth}
		\centering
		\scalebox{0.62}{
			\input{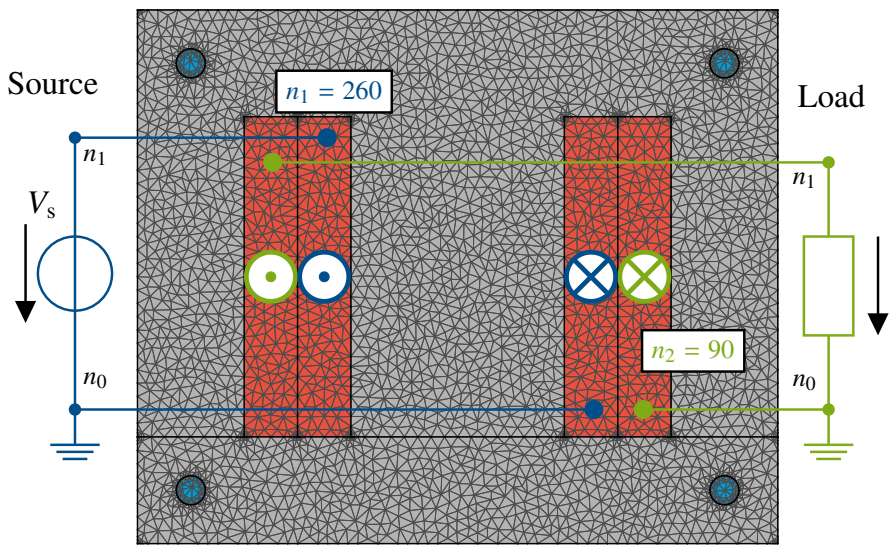}
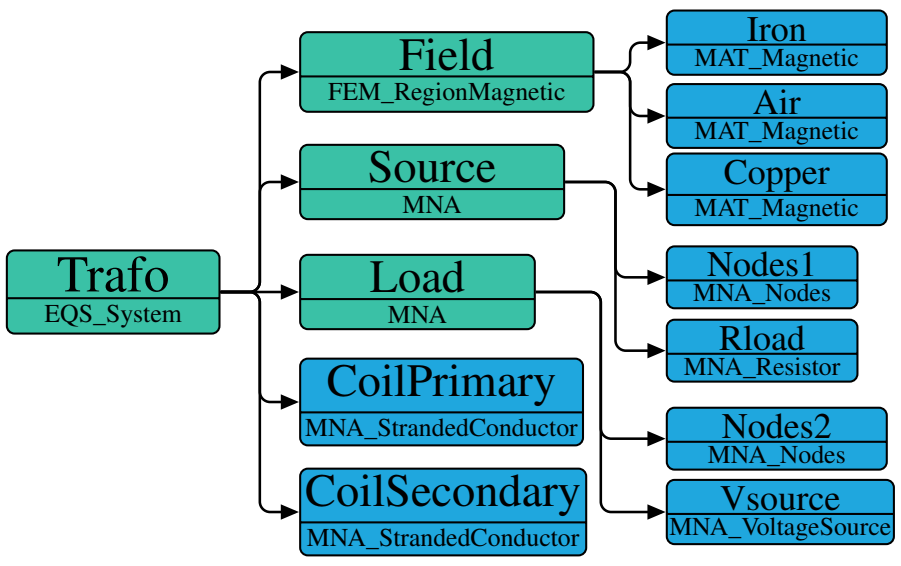
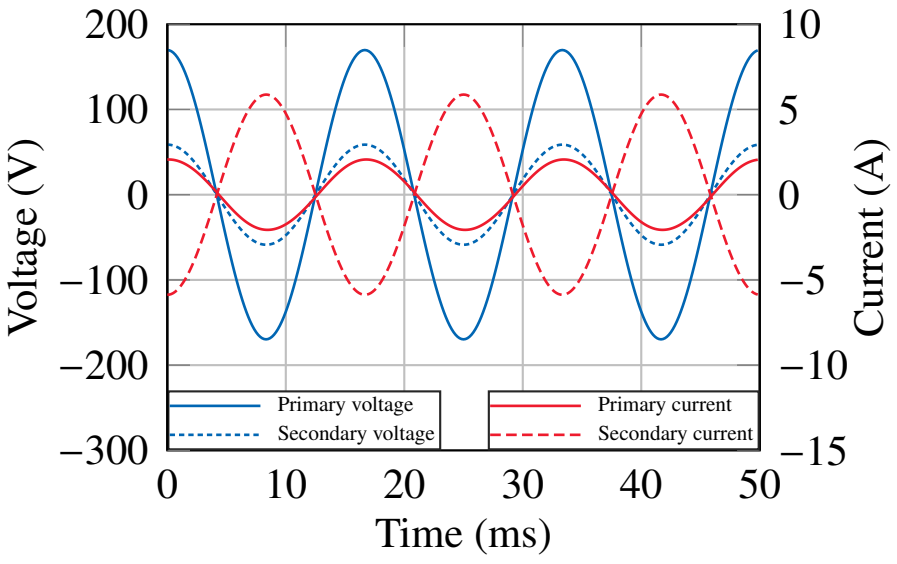
		}
		\caption{Transformer geometry and connected circuits.}
		\label{fig:examples:trafo:geometry}
	\end{subfigure}
	\hfill
	\begin{subfigure}[B]{0.36\textwidth}
		\centering
		\scalebox{0.97}{
\tikzset{
	arrow/.style={
		->,
		line width=0.5pt,
		-{Triangle[length=1.25mm,width=1mm]},
	}
}

\newcommand{\ElementNode}[3]{%
	\node[
	draw,
	rectangle,
	rounded corners=1.5pt,
	inner sep=0.5pt,
	fill opacity=0.9,
	text opacity=1,
	anchor=west,
	align=center,
	#3
	] (#1) {#2};
}

\newcommand{\ElementNodeSplit}[4]{%
	\node[
	draw,
	rectangle,
	rounded corners=1.5pt,
	inner sep=1pt,
	fill opacity=0.9,
	text opacity=1,
	shape=rectangle split,
	rectangle split parts=2,
	anchor=west,
	align=center,
	#4
	] (#1) {#2 \nodepart{second} #3};
}

\newcommand{\LeftRightArrow}[2]{%
	\draw[arrow, rounded corners=2pt]
	let
	\p1 = (#1),
	\p2 = (#2),
	\p3 = ($(#1)!0.5!(#2)$)
	in
	(\p1)
	-- (\x3,\y1)
	-- (\x3,\y2)
	-- (\p2);
}

\newcommand{\TopDownArrow}[2]{%
	\draw[arrow, rounded corners=2pt]
	let
	\p1 = (#1),
	\p2 = (#2),
	\p3 = ($(#1)!0.5!(#2)$)
	in
	(\p1)
	-- (\x1,\y3)
	-- (\x2,\yy)
	-- (\p2);
}

\newcommand{\DirectArrow}[2]{%
	\draw[arrow, rounded corners=1pt]
	let
	\p1 = (#1),
	\p2 = (#2)
	in
	(\p1)-- (\p2);
}

\begin{tikzpicture}
	\newcommand{\colOne}{TUDa-3a}
	\newcommand{\colTwo}{TUDa-2a}
	
	\newcommand{\xOne}{2}
	\newcommand{\xTwo}{4.5}
	\newcommand{\yOne}{0.75}

	\ElementNodeSplit{Trafo}{Trafo}{\tiny EQS\_System}{fill=\colOne, at={(0,0)}, minimum width=1.45cm,minimum height=0.5cm}
	
	\ElementNodeSplit{Field}{Field}{\tiny FEM\_RegionMagnetic}{fill=\colOne,  at={(\xOne,2*\yOne)}, minimum width=2.0cm,minimum height=0.45cm,font=\small}
	\ElementNodeSplit{Source}{Source}{\tiny MNA}{fill=\colOne,  at={(\xOne,1*\yOne)}, minimum width=1.8cm,minimum height=0.45cm,font=\small}
	\ElementNodeSplit{Load}{Load}{\tiny MNA}{fill=\colOne, at={(\xOne,0*\yOne)}, minimum width=1.6cm,minimum height=0.45cm,font=\small}
	
	\ElementNodeSplit{CoilPrimary}{CoilPrimary}{\tiny MNA\_StrandedConductor}{fill=\colTwo, at={(\xOne,-1*\yOne)}, minimum width=1.4cm,minimum height=0.45cm,font=\small}
	
	\ElementNodeSplit{CoilSecondary}{CoilSecondary}{\tiny MNA\_StrandedConductor}{fill=\colTwo, at={(\xOne,-2*\yOne)}, minimum width=1.4cm,minimum height=0.45cm,font=\small}

	\LeftRightArrow{Trafo.east}{Field.west}
	\LeftRightArrow{Trafo.east}{Source.west}
	\DirectArrow{Trafo.east}{Load.west}	
	\LeftRightArrow{Trafo.east}{CoilPrimary.west}
	\LeftRightArrow{Trafo.east}{CoilSecondary.west}

	\ElementNodeSplit{Iron}{Iron}{\tiny MAT\_Magnetic}{fill=\colTwo,  at={(\xTwo,2*\yOne+0.2)}, minimum width=1.5cm, text height=0.18cm,font=\scriptsize,inner sep=0.5pt}
	\ElementNodeSplit{Air}{Air}{\tiny MAT\_Magnetic}{fill=\colTwo,  at={(\xTwo,2*\yOne-0.3)}, minimum width=1.5cm, text height=0.18cm,font=\scriptsize,inner sep=0.5pt}
	\ElementNodeSplit{Copper}{Copper}{\tiny MAT\_Magnetic}{fill=\colTwo,  at={(\xTwo,2*\yOne-0.8)}, minimum width=1.5cm, text height=0.18cm,font=\scriptsize,inner sep=0.5pt}
	
	\LeftRightArrow{Field.east}{Iron.west}
	\LeftRightArrow{Field.east}{Air.west}
	\LeftRightArrow{Field.east}{Copper.west}

	\ElementNodeSplit{N1}{Nodes1}{\tiny MNA\_Nodes}{fill=\colTwo,  at={(\xTwo,0.1)}, minimum width=1.3cm, text height=0.18cm,font=\scriptsize,inner sep=0.5pt}
	\ElementNodeSplit{R}{Rload}{\tiny MNA\_Resistor}{fill=\colTwo,  at={(\xTwo,-0.4)}, minimum width=1.3cm, text height=0.18cm,font=\scriptsize,inner sep=0.5pt}
	
	\LeftRightArrow{Source.east}{N1.west}
	\LeftRightArrow{Source.east}{R.west}

	\ElementNodeSplit{N2}{Nodes2}{\tiny MNA\_Nodes}{fill=\colTwo,  at={(\xTwo,-1)}, minimum width=1.5cm, text height=0.18cm,font=\scriptsize,inner sep=0.5pt}
	\ElementNodeSplit{V2}{Vsource}{\tiny MNA\_VoltageSource}{fill=\colTwo,  at={(\xTwo,-1.5)}, minimum width=1.5cm, text height=0.18cm,font=\scriptsize,inner sep=0.5pt}
	
	\LeftRightArrow{Load.east}{N2.west}
	\LeftRightArrow{Load.east}{V2.west}

\end{tikzpicture}
		}
		\caption{Schematic equation system for the transformer example.}
		\label{fig:examples:trafo:schematic}
	\end{subfigure}
	\hfill
	\begin{subfigure}[B]{0.33\textwidth}
		\centering
		\begin{tikzpicture}
	\pgfplotsset{every axis/.append style={font=\footnotesize}}
	\begin{axis}[%
		width=5.5cm,
		height=4.4cm,
		scale only axis=false,
		xmin=0,
		xmax=50,
		each nth point=1,
		xlabel={Time (ms)},
		ylabel = {Voltage (V)},
		ymin=-300,
		ymax=200,
		ytick distance = 100,
		xlabel style={yshift=0.2cm},
		ylabel style={yshift=-0.3cm},
		xtick distance = 10,
		xmajorgrids,
		ymajorgrids,
		legend columns=1,
		legend style={at={(0.0,0.0)}, anchor=south west, legend cell align=left, align=left, draw=white!15!black, nodes={scale=0.5}, column sep=2pt,inner sep=0},
		]
		\addplot [color=TUDa-1b, line width=0.5pt]
		table[x expr=\thisrow{Time}*1000,y=V1,col sep=comma] {images/trafo/trafoValues.txt};
		\addlegendentry{Primary voltage}
		
		\addplot [color=TUDa-1b, line width=0.5pt,dash pattern={on 1pt off 0.75pt}]
		table[x expr=\thisrow{Time}*1000,y=V2,col sep=comma] {images/trafo/trafoValues.txt};
		\addlegendentry{Secondary voltage}
	\end{axis}
	
	\begin{axis}[%
		width=5.5cm,
		height=4.4cm,
		scale only axis=false,
		xmin=0,
		xmax=50,
		ymin=-15,
		ymax=10,
		ytick distance=5,
		each nth point=1,
		xlabel={Time (ms)},
		ylabel = {Current (A)},
		legend style={at={(1.0,0.0)}, anchor=south east, legend cell align=left, align=left, draw=white!15!black, nodes={scale=0.5}, column sep=2pt,inner sep=0},
		axis x line=none,
		ylabel near ticks, 
		yticklabel pos=right,
		ylabel = {Current (A)},
		ylabel style={yshift=0.2cm}
		]
		
		\addplot [color=TUDa-9b, line width=0.5pt]
		table[x expr=\thisrow{Time}*1000,y=I1,col sep=comma] {images/trafo/trafoValues.txt};
		\addlegendentry{Primary current}
		
		\addplot [color=TUDa-9b, line width=0.5pt,dash pattern={on 2pt off 1pt}]
		table[x expr=\thisrow{Time}*1000,y=I2,col sep=comma] {images/trafo/trafoValues.txt};
		\addlegendentry{Secondary current}
	\end{axis}
\end{tikzpicture}%
%
		\vspace{-0.2cm}
		\caption{Voltages and currents in time.}
		\label{fig:examples:trafo:voltage}%
	\end{subfigure}
	\caption{Field-circuit coupled transformer example, adapted and extended from FEMM \cite{Meeker_2018aa}. The field and circuit are coupled with stranded conductors and solved harmonically as coupled system. The resulting currents and voltages are in good agreement with FEMM.}
\end{figure*}

\subsection{Field-Circuit Coupled Transformer}
\label{sec:Examples:Trafo}
\noindent
As a second example, we have a look at the field-circuit coupled transformer model from the FEMM examples\footnote{\href{https://www.femm.info/wiki/MyTransformer}{www.femm.info/wiki/MyTransformer}}. The geometry and connected circuits are depicted in \cref{fig:examples:trafo:geometry}. The goal is to find the transformer's operating point for a voltage excitation at the primary and a load resistor at the secondary side. 

The code for solving this problem in AMIGA is given in \cref{lst:trafo}. We start by creating a magnetic FEM region where we specify a depth of \SI{1.625}{in}. AMIGA uses \textbf{SI units} in all implementations, so the value is recalculated to meters. We then import the FEMM mesh from the \texttt{ans} file and also rescale to meters. As an implementation detail, it should be noted that the \textbf{model depth} is encoded into the system matrices, i.e., although the fields are 2D we perform the FE integration steps as if we were in 3D. This ensures that we directly obtain the correct values for voltages, flux linkages, torque, etc. 

We continue to set materials to the corresponding regions in lines 5--7. Basic materials, such as air and copper, are predefined. Additionally, the FEMM material library may be accessed since FEMM is included as submodule in the framework. If unknown, region and line numbers may be plotted. The field is fully defined by prescribing a Dirichlet condition on the line numbers that belong to the boundary. 
Further, we define the primary and secondary circuits, as already explained in the first example. A sinusoidal voltage source with \SI{120}{\volt rms} and \SI{60}{\hertz} is connected to the primary side. At the secondary side, a resistor with $R = \SI{10}{\ohm}$ is connected.

The field-circuit connection is performed with stranded conductors in lines 19--24. First, the connections are defined in a struct with the `Regions' and `Direction' fields. The regions for each entry will be connected in parallel (here just the respective region number is used). The direction specifies if current flows out of plane ($+1$) or into it ($-1$). Each additional struct entry represents further conducting regions which are connected in series. The stranded conductors are created by specifying the connected material and circuit, as well as additional parameters such as the number of turns and DC resistance.

A common equation system is created and all elements are added to it in lines 26--31. The schematic structure is shown in \cref{fig:examples:trafo:schematic}. Even though field and circuits are well defined systems on their own, they can be used as elements/primitive stamps for the overall system. 

Finally, the fundamental frequency is set to \SI{60}{\hertz} and the monolithically coupled system is solved using the first three harmonics in lines 33--34. Again, all elements are automatically postprocessed such that relevant values are directly available. The voltages and currents at the primary and secondary side are plotted in \cref{fig:examples:trafo:voltage}. Compared to FEMM, the current fundamentals differ by $\approx$ \SI{1}{\percent}. This is a good agreement considering that the time-harmonic averaging rules are different in FEMM. Furthermore, in FEMM it is necessary to manually update the currents and iterate until the voltages converge. Thus, AMIGA can be seen as valuable extension of FEMM for coupled systems in the \mbox{(multi-)}harmonic and transient setting.

\begin{figure*}[t!]
	\captionsetup[subfigure]{justification=centering}
	\begin{subfigure}[B]{0.42\textwidth}
		\centering
		\scalebox{0.54}{
			\input{images/pmsm/pmsm_image.tex}
		}
		\caption{Half four-pole PMSM model with materials, phase definitions, and boundary conditions. 
		}
		\label{fig:examples:pmsm:geometry}
	\end{subfigure}
	\begin{subfigure}[B]{0.57\textwidth}
		\centering
		\begin{tikzpicture}
	\pgfplotsset{every axis/.append style={font=\footnotesize}}
	\begin{axis}[
		name=mainplot,
		width=5.2cm,
		height=5.2cm,
		ymin =-0.5,
		ymax = 0.5,
		xmin = -0.5,
		xmax = 0.5,
		xtick = {-0.4,-0.2,...,0.4},
		ytick = {-0.4,-0.2,...,0.4},
		view={0}{90},
		colorbar,
		point meta min=-0.25,
		point meta max=0.25,
		colorbar style={
			ylabel={\small~~Torque (Nm)}, 
			yticklabel style={
				/pgf/number format/fixed,
				/pgf/number format/precision=1
			},
			xshift=-0.0cm,
			ylabel style={yshift=-2.65cm, font=\normalsize, color=black},
			ytick={-0.2,-0.1,0,0.1,0.2},
		},
		colormap/jet,
		xlabel=$i_d$ (\si{\ampere}),
		ylabel=$i_q$ (\si{\ampere}),
		ylabel style={yshift=-0.25cm},
		]	
		
		\addplot3[surf, mesh/rows=11, shader=interp, 
			fill opacity=1,
			draw=none,
			forget plot,
			line width=0.5pt] table[col sep=comma,x=i_d,y=i_q,z=Torque] {images/pmsm/data/Torque_map.txt};
			
		\addplot3[
			contour prepared={
				labels={true},
				label distance = 70pt,
				labels over line,
				draw color=black,
				/pgfplots/contour/every contour label/.append style={font=\small},
				/pgfplots/contour/every contour label/.append style={/pgf/number format/fixed}
			},
			thin,
			forget plot,
		] table[col sep=space] {images/pmsm/data/Contour_Torque.txt};
		
		\addplot[thick,TUDa-4b] table[x=ID_MTPA,y=IQ_MTPA,col sep=comma] {images/pmsm/data/MTPA_values.txt};
		\addlegendentry{MTPA}
		
		\node[inner sep=0pt] (pointZero) at (axis cs:0, 0) {};
		\node[inner sep=0pt] (pointOne) at (axis cs:-0.063158019496333, 0.244588174546611) {}; 
		
	\end{axis}
	
	\begin{axis}[
		at={(mainplot.north east)}, 
		anchor=north east,
		xshift=5.2cm, yshift=-0cm,
		width=4.2cm, height=3.15cm,
		ymin=0,
		ymax=0.15,
		xlabel style={yshift=0cm,font=\small},
		ylabel style={yshift=-0.1cm,font=\small},
		xmajorgrids,
		ymajorgrids,
		xmin=0,
		xmax=60,
		xtick={0,10,...,60},
		tick label style={
			/pgf/number format/fixed,
			/pgf/number format/precision=3,
			/pgf/number format/1000 sep={}
		},
		name=inset,
		]
		\addplot [color=black, line width=0.5pt]
		table[x=Angles,y=TorqueRipple,col sep=comma] {images/pmsm/data/TorqueProfiles.txt};
		\addplot[
			color=black,
			dashed,
			thick
		] coordinates {
			(0, 0.09)
			(60, 0.09)
		};
		\node[inner sep=0pt] (pointTwo) at (axis cs:0, 0.09) {};
		
	\end{axis}
	
	\draw[-stealth, thick] (pointTwo) -- (pointOne);

	\begin{axis}[
		at={(mainplot.south east)}, 
		anchor=south east,
		xshift=5.2cm, yshift=-0cm,
		width=4.2cm, height=3.15cm,
		xlabel={Rotation Angle ($^\circ$)},
		ymin=-0.075,
		ymax=0.075,
		xlabel style={yshift=0.1cm,font=\small},
		ylabel style={yshift=-0.1cm,font=\small},
		xmajorgrids,
		ymajorgrids,
		xmin=0,
		xmax=60,
		xtick={0,10,...,60},
		ytick={-0.1,-0.05,0,0.05},
		scaled ticks=false,
		tick label style={
			/pgf/number format/.cd,
			fixed,
			precision=3,
			1000 sep={},
			/tikz/.cd
		},
		name=inset,
		]
		\addplot [color=black, line width=0.5pt]
		table[x=Angles,y=CoggingTorque,col sep=comma] {images/pmsm/data/TorqueProfiles.txt};
		
		\addplot[
		color=black,
		dashed,
		thick
		] coordinates {
			(0, 0.0)
			(60, 0.0)
		};
		
		\node[inner sep=0pt] (pointThree) at (axis cs:0.05, 0.0) {};
	\end{axis}
	
	\draw[-stealth, thick] (pointThree) -- (pointZero);
	
\end{tikzpicture}
		\caption{Torque map including MTPA curve and two highlighted operating points.}
		\label{fig:examples:pmsm:mtpa}
	\end{subfigure}\\
	\begin{subfigure}[B]{0.42\textwidth}
		\centering
		\includegraphics[width=\linewidth]{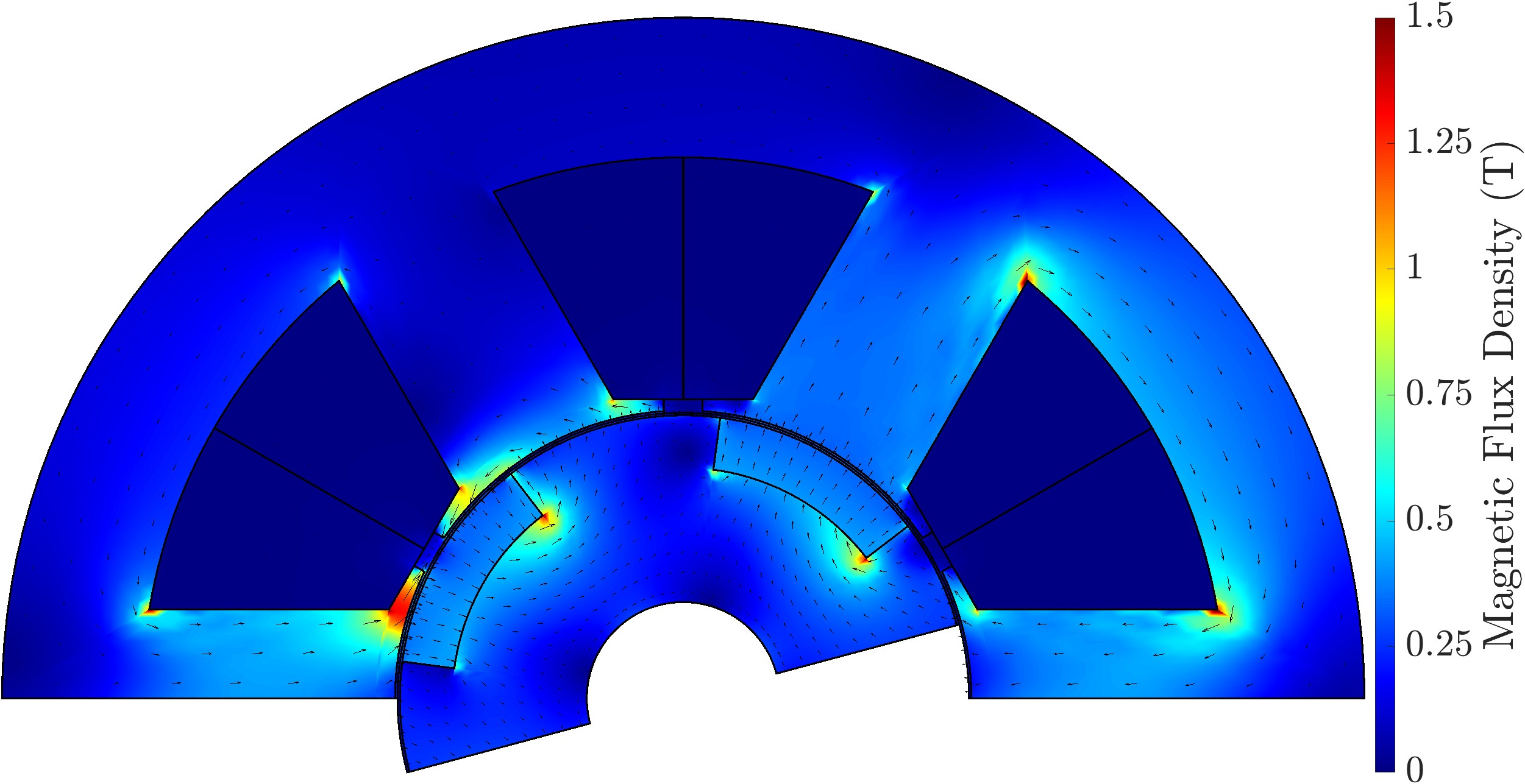}%
		\caption{Magnetic flux density.}
		\label{fig:examples:pmsm:mfd}
	\end{subfigure}
	\hfill
	\begin{subfigure}[B]{0.26\textwidth}
		\centering
		\begin{tikzpicture}
	\pgfplotsset{every axis/.append style={font=\footnotesize}}
	\begin{axis}[
		width=5.2cm,
		height=5.2cm,
		ytick distance=0.02,
		tick label style={
			/pgf/number format/.cd,
			/pgf/number format/fixed,
			1000 sep = {},
		},
		view={0}{90},
		colormap/jet,
		xlabel= Speed (rpm),
		ylabel= Torque (Nm),
		ylabel style={yshift=-0.15cm},
		]	
		
		\addplot3[surf, mesh/rows=70, shader=interp, 
		fill opacity=1,
		draw=none,
		unbounded coords=jump,
		line width=0.5pt] table[col sep=comma,x=rpm,y=torque,z=eta] {images/pmsm/data/efficiency_map.txt};
		
		\addplot3[
		contour prepared={
			labels={true},
			label distance = 75pt,
			labels over line,
			draw color=black,
			/pgfplots/contour/every contour label/.append style={font=\small},
			/pgfplots/contour/every contour label/.append style={/pgf/number format/fixed}
		},
		thin,
		] table[col sep=space] {images/pmsm/data/efficiency_map_contour.txt};
		
	\end{axis}
\end{tikzpicture}%
\vspace{-0.2cm}%
		\caption{Simulated efficiency map.}
		\label{fig:examples:pmsm:EffSim}
	\end{subfigure}
	\hfill
	\begin{subfigure}[B]{0.31\textwidth}
		\centering
		\begin{tikzpicture}
	\pgfplotsset{every axis/.append style={font=\footnotesize}}
	\begin{axis}[
		width=5.2cm,
		height=5.2cm,
		ytick distance=0.02,
		tick label style={
			/pgf/number format/.cd,
			/pgf/number format/fixed,
			1000 sep = {},
		},
		view={0}{90},
		yticklabel=\empty,
		colorbar,
		colorbar style={
			ylabel={\small Efficiency (\%)},
			yticklabel style={
				/pgf/number format/fixed,
				/pgf/number format/precision=1
			},
			xshift=-0.0cm,
			ylabel style={yshift=-2.5cm, font=\normalsize, color=black},
			ytick={0,20,40,60,80,90},
		},
		colormap/jet,
		xlabel= Speed (rpm),
		ylabel style={yshift=-0.25cm},
		]	
		
		\addplot3[surf, mesh/rows=30, shader=interp, 
		fill opacity=1,
		draw=none,
		unbounded coords=jump,
		line width=0.5pt] table[col sep=comma,x=rpm,y=torque,z=eta] {images/pmsm/data/efficiency_map_meas.txt};
		
		\addplot3[
		contour prepared={
			labels={true},
			label distance = 75pt,
			labels over line,
			draw color=black,
			/pgfplots/contour/every contour label/.append style={font=\small},
			/pgfplots/contour/every contour label/.append style={/pgf/number format/fixed}
		},
		thin,
		] table[col sep=space] {images/pmsm/data/efficiency_map_meas_contour.txt};
		
	\end{axis}
\end{tikzpicture}%
\vspace{-0.2cm}%
		\caption{Measured efficiency map \cite{Dhakal_2025aa}.}
		\label{fig:examples:pmsm:EffMeas}
	\end{subfigure}
	\caption{Simulation setup and results for the PMSM example. The machine from \cite{Kumar-Dhakal_2024aa} is rebuilt in IGA and simulated for various operating points to find the MTPA curve. From this, the efficiency map is computed and compared to measurements.}
	\label{fig:examples:pmsm:res}
\end{figure*}

\begin{lstlisting}[label=lst:trafo,caption={Field-circuit coupled transformer example.}]
	%% Numerical Discretization
	Field = FEM_RegionMagnetic(1.625*0.0254); %1.625 in depth
	Field.importFEMM_ans('mytransformer.ans', 0.0254);
	% Materials
	Air = MAT_Air(Field, 6:9);
	Iron = MAT_Magnetic(Field, [5,10], "FEMMname", "M-45 Steel");
	Copper = MAT_Copper(Field, 1:4);
	% Boundary Conditions
	FEM_BCdirichlet(Field, [1,2,13,18,19,22]);
	%% Circuits
	Source = MNA();
	VoltageFun = @(t) 120*sqrt(2)*cos(2*pi*60*t);
	Vsource = MNA_VoltageSource(VoltageFun);
	Source.addElement(Vsource, [1,0]);
	Load = MNA();
	Rload = MNA_Resistor(10);
	Load.addElement(Rload, [1,0])
	%% Field-Circuit Coupling
	phasesL(1).Regions = 3; phasesL(1).Direction = 1;
	phasesL(2).Regions = 4; phasesL(2).Direction = -1;
	CoilPrimary = MNA_StrandedConductor(Copper, phasesL, Source, [1,0], "NumberWindings", 260, "Resistance", 0.0048);
	phasesR(1).Regions = 2; phasesR(1).Direction = 1;
	phasesR(2).Regions = 1; phasesR(2).Direction = -1;
	CoilSecondary = MNA_StrandedConductor(Copper, phasesR, Load, [1,0], "NumberWindings", 90, "Resistance", 0.0017);
	%% Add all components to a common equation system
	Trafo = EQS_System();
	Trafo.addElement(Field);
	Trafo.addElement(Source);
	Trafo.addElement(Load);
	Trafo.addElement(CoilPrimary);
	Trafo.addElement(CoilSecondary);
	%% Harmonic Solving
	Trafo.setFundamentalFrequency(60);
	Trafo.solveHarmonic("HarmonicsCos", 1:3, "HarmonicsSin", 1:3);
\end{lstlisting}


\subsection{Permanent Magnet Synchronous Machine}
\label{sec:Examples:PMSM}
\noindent
Now that we have covered the basic functionality and usage, let's focus on the main concern of AMIGA: the simulation of electric machines using IGA. For this, we consider the PMSM published in~\cite{Muetze_2025aa} with measurement data available in~\cite{Kumar-Dhakal_2024aa}. The machine is a small four-pole motor with inset Ferrite magnets as shown in~\cref{fig:examples:pmsm:geometry}. Due to symmetry, only half of the machine is simulated. The IGA patches can be seen on the right side of the figure. On the left side, the knot lines of the discretization (similar to a FE mesh) are additionally highlighted. The rotor magnets are radially magnetized. We set homogeneous Dirichlet conditions at $\Gamma_\mathrm{d}$ and periodic conditions at $\Gamma_\mathrm{p}$. The rotor-stator coupling is performed at $\Gamma_\mathrm{ag}$ with Harmonic Mortaring, which is a sliding interface type.

The steps for defining geometry, materials, and boundary conditions are similar to the previous example. The IGA implementations follow the same principles as the ones for standard FE. The matrix assembly also uses the same integration routines in the background. For conciseness, we do not include code from here on and refer to the code repository instead. 

The motor is further coupled to an electric circuit with three current sources that are connected to the three phases. A common task for PMSMs is to find the best operation point and calculate an efficiency map. For the example here, we calculate the Maximum Torque Per Ampere (MTPA) curve and disregard flux weakening. For this, we calculate the mean torque for different direct and quadrature currents $(i_d, i_q)$ on a predefined grid. For each grid point, a series of static simulations is conducted to calculate the mean torque. The torque repeats after \SI{30}{\degree}, so only a reduced set of rotation angles is necessary. The resulting torque map and two highlighted operating points are shown in \cref{fig:examples:pmsm:mtpa}. In the torque map, the MTPA curve represents the highest average torque for a given current value.

An exemplary field plot is shown in \cref{fig:examples:pmsm:mfd}. The field-circuit coupling also postprocesses the magnetic flux linkages. From these, we determine the analytic PMSM model which is defined by the magnet flux linkage $\Psi_{\mathrm{pm}}$ and the $L_d$ and $L_q$ inductances \cite{Umans_2013aa}. These simulated values are compared to the reference values from \cite{Muetze_2025aa} in \cref{tab:example:pmsm:Lumped} and show good agreement.
\begin{table}[h]
	\centering
	\caption{Comparison of simulated and measured values for the PMSM under consideration. Reference values from \cite{Muetze_2025aa}.}
	\begin{tabular}{c|c|c|c|}
		\cline{2-4}
		& $\Psi_{\mathrm{pm}}$ & $L_d$ & $L_q$ \\
		\hline
		\multicolumn{1}{|c|}{Simulation} & \SI{0.1144}{\weber} & \SI{0.2051}{\henry} & \SI{0.3366}{\henry} \\
		\hline
		\multicolumn{1}{|c|}{Reference} & \SI{0.1144}{\weber} & \SI{0.2055}{\henry} & \SI{0.3320}{\henry} \\
		\hline
	\end{tabular}
	\label{tab:example:pmsm:Lumped}
\end{table}

Finally, the efficiency map can be computed by calculating the losses at the MTPA operating points. Apart from the DC losses, which are automatically included in the stranded conductor model, the framework provides an integration scheme for Bertotti's formula \cite{Bertotti_1998aa} to estimate hysteresis, eddy current, and excess losses. Lastly, friction losses are included with a quadratic fit depending on the rotation speed. The simulated efficiency map is plotted in \cref{fig:examples:pmsm:EffSim} and is in good agreement with the measured efficiency map from \cref{fig:examples:pmsm:EffMeas}.

\begin{figure*}[t!]
	\captionsetup[subfigure]{justification=centering}
	\begin{subfigure}[B]{0.33\textwidth}
		\centering
		\scalebox{0.6}{
			\input{images/im/im_image.tex}
		}
		\caption{Quarter induction machine model including materials, phase definitions, and boundary conditions.}
		\label{fig:examples:im:geometry}
	\end{subfigure}
	\hfill
	\begin{subfigure}[B]{0.33\textwidth}
		\centering
		\includegraphics[height=4.9cm]{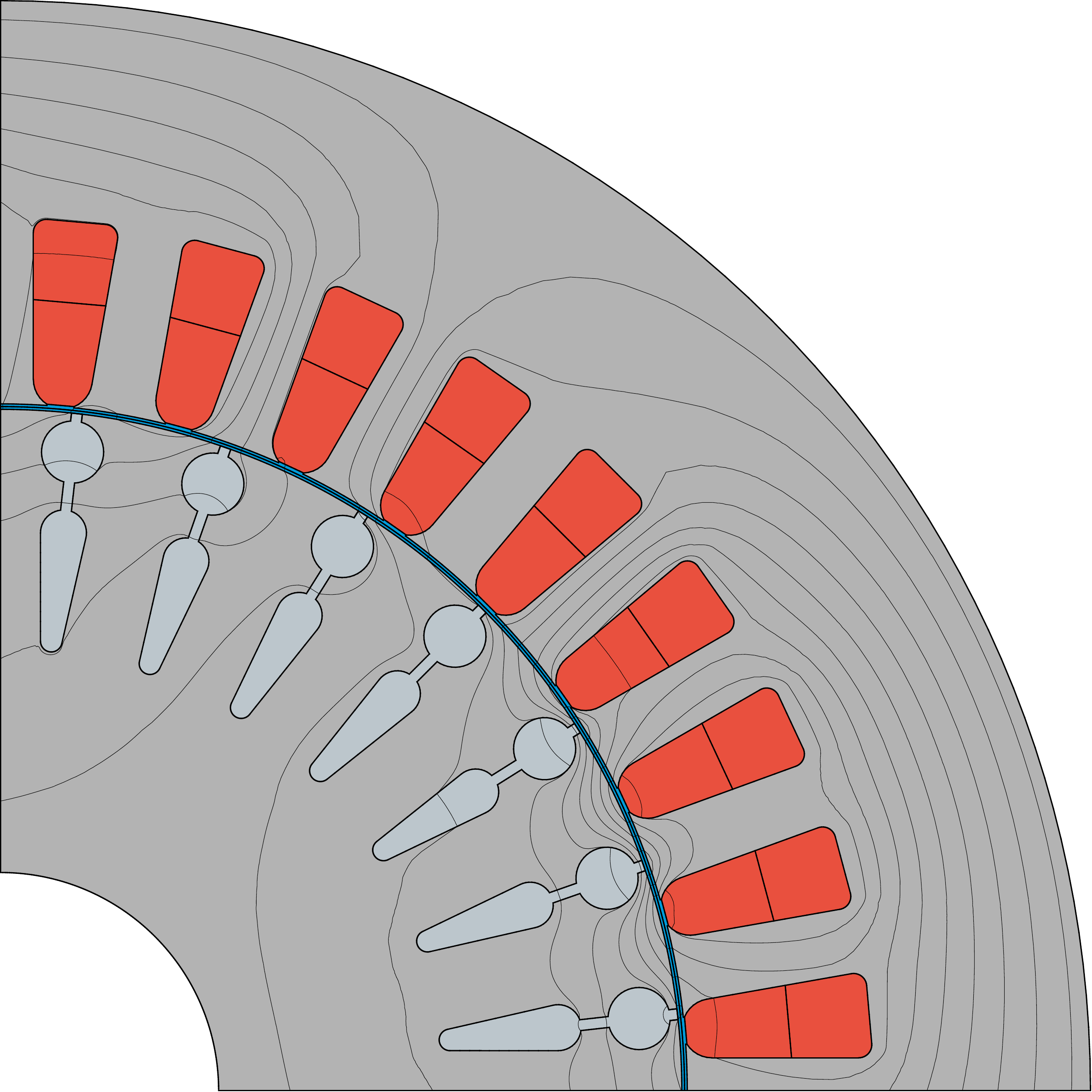}
		\caption{Short circuit magnetic potential lines.}
		\label{fig:examples:im:ShortCircuit:FluxLines}
	\end{subfigure}%
	\hfill
	\begin{subfigure}[B]{0.33\textwidth}
		\centering
		\includegraphics[height=4.9cm]{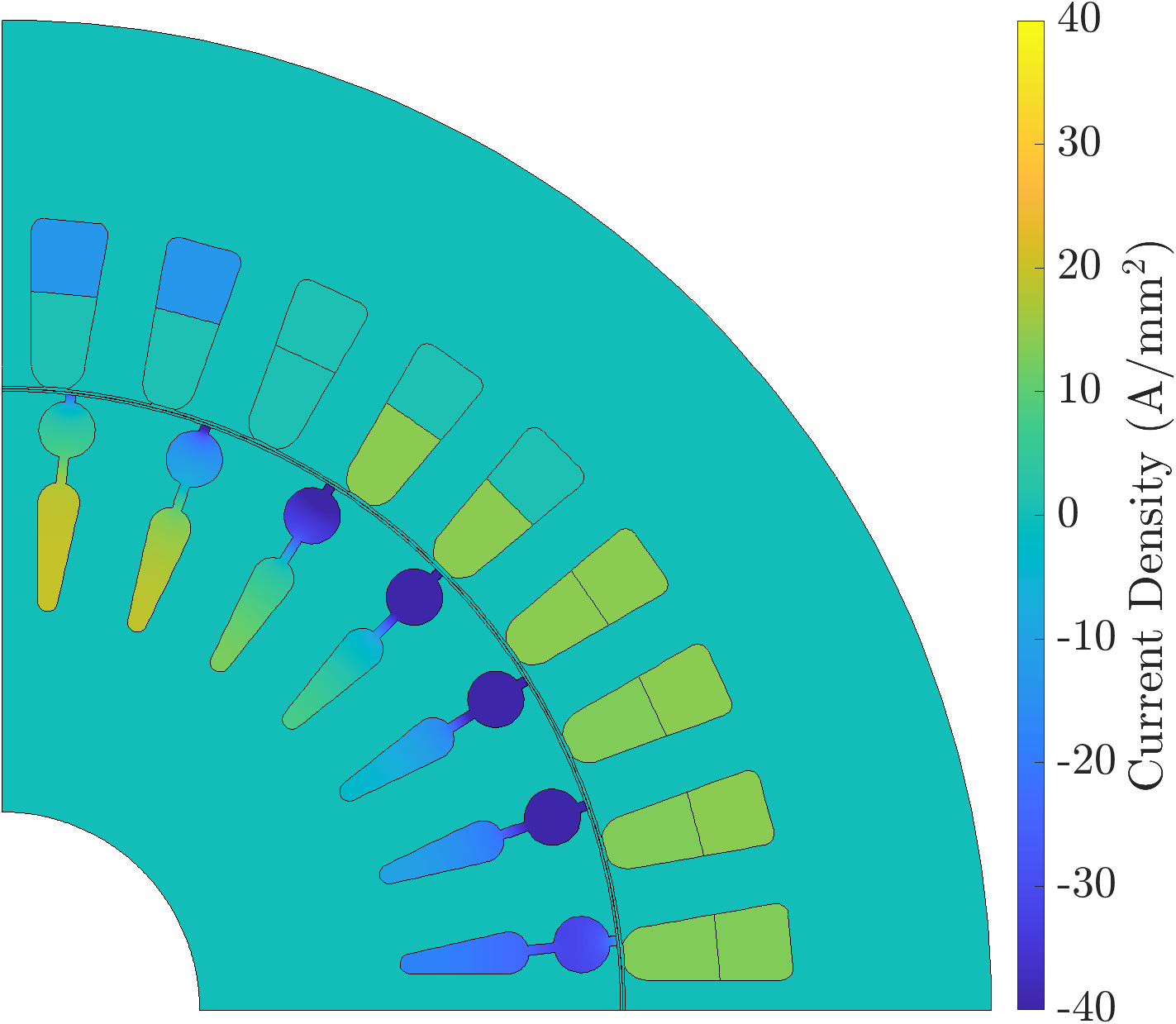}
		\caption{Short circuit electric current density.}
		\label{fig:examples:im:ShortCircuit:CurrentDensity}
	\end{subfigure}\\
	\begin{subfigure}[B]{0.33\textwidth}
		\centering
		\scalebox{0.75}{
			\input{images/im/images/im_stator_circuit.tex}
		}
		\caption{Stator circuit with sinusoidal voltage excitation and stranded conductor coupling.}
		\label{fig:examples:im:statorCircuit}
	\end{subfigure}%
	\hfill
	\begin{subfigure}[B]{0.33\textwidth}
		\centering
		\scalebox{0.65}{
			\input{images/im/images/im_rotor_circuit.tex}
		}
		\caption{Antiperiodic squirrel-cage circuit with closed end rings and solid conductor coupling.}
		\label{fig:examples:im:rotorCircuit}
	\end{subfigure}
	\hfill
	\begin{subfigure}[B]{0.33\textwidth}
		\centering
		\begin{tikzpicture}
	\pgfplotsset{every axis/.append style={font=\footnotesize}}
	\begin{axis}[%
		width=6.25cm,
		height=4cm,
		scale only axis=false,
		xmin=0,
		ymin=0,
		ymax=4.5,
		ytick distance=1,
		xtick distance=10,
		xmax=50,
		tick label style={
			/pgf/number format/.cd,
			/pgf/number format/fixed,
			1000 sep = {},
		},
		xlabel={Phase voltage (V rms)},
		ylabel = {Torque (Nm)},
		xlabel style={yshift=0.25cm},
		ylabel style={yshift=-0.7cm},
		xmajorgrids,
		ymajorgrids,
		legend style={at={(1.0,1.0)}, anchor=north east, legend cell align=left, align=left, draw=white!15!black, nodes={scale=0.75}, column sep=2pt,row sep=-0.1cm,inner sep=0pt}
		]
		
		\addplot [color=TUDa-1b, line width=0.5pt, legend image post style={mark={triangle}}]
		table[x=f10_u_num,y=f10_T_num,col sep=comma] {images/im/data/locked_num.txt};
		\addlegendentry{10 Hz}
		
		\addplot [color=TUDa-1b, only marks, mark=triangle, mark size=2pt, line width=0.2pt,forget plot]
		table[x=f10_u_meas,y=f10_T_meas,col sep=comma] {images/im/data/locked_meas_f10.txt};

		\addplot [color=TUDa-3b, line width=0.5pt, legend image post style={mark={diamond}}]
		table[x=f20_u_num,y=f20_T_num,col sep=comma] {images/im/data/locked_num.txt};
		\addlegendentry{20 Hz}
		
		\addplot [color=TUDa-3b, only marks, mark=diamond, mark size=2pt, line width=0.2pt,forget plot]
		table[x=f20_u_meas,y=f20_T_meas,col sep=comma] {images/im/data/locked_meas_f20.txt};

		\addplot [color=TUDa-5b, line width=0.5pt, legend image post style={mark={square}, mark size=1.5pt}]
		table[x=f30_u_num,y=f30_T_num,col sep=comma] {images/im/data/locked_num.txt};
		\addlegendentry{30 Hz}
		
		\addplot [color=TUDa-5b, only marks, mark=square, mark size=1.5pt, line width=0.2pt,forget plot]
		table[x=f30_u_meas,y=f30_T_meas,col sep=comma] {images/im/data/locked_meas_f30.txt};

		\addplot [color=TUDa-7b, line width=0.5pt, legend image post style={mark={triangle}, mark options={rotate=180}}]
		table[x=f40_u_num,y=f40_T_num,col sep=comma] {images/im/data/locked_num.txt};
		\addlegendentry{40 Hz}
		
		\addplot [color=TUDa-7b, only marks, mark=triangle, mark options={rotate=180} , mark size=2pt, line width=0.2pt,forget plot]
		table[x=f40_u_meas,y=f40_T_meas,col sep=comma] {images/im/data/locked_meas_f40.txt};

		\addplot [color=TUDa-9b, line width=0.5pt, legend image post style={mark={o}, mark size=1.75pt}]
		table[x=f50_u_num,y=f50_T_num,col sep=comma] {images/im/data/locked_num.txt};
		\addlegendentry{50 Hz}
		
		\addplot [color=TUDa-9b, only marks, mark=o, mark size=1.75pt, line width=0.2pt,forget plot]
		table[x=f50_u_meas,y=f50_T_meas,col sep=comma] {images/im/data/locked_meas_f50.txt};

	\end{axis}

	\begin{axis}[
		hide axis,
		width=6.25cm,
		height=4cm,
		scale only axis=false,
		xmin=0,
		ymin=0,
		ymax=4.5,
		xmax=50,
		legend style={at={(0.0,1.0)}, anchor=north west, legend cell align=left, align=left, draw=white!15!black, nodes={scale=0.75}, column sep=2pt,inner sep=0pt,row sep=-0.1cm}
		]
		
		\addlegendimage{black, thick}
		\addlegendentry{IGA Simulation}
		
		\addlegendimage{
			legend image code/.code={
				\draw[color=TUDa-1a, only marks, mark=triangle, mark size=2pt]
				plot coordinates {(0cm,0cm)};
				\draw[color=TUDa-3a, only marks, mark=diamond, mark size=2pt]
				plot coordinates {(0.15cm,0cm)};
				\draw[color=TUDa-5a, only marks, mark=square, mark size=1.5pt]
				plot coordinates {(0.30cm,0cm)};
				\draw[color=TUDa-7a, only marks, mark=triangle, mark options={rotate=180} , mark size=2pt]
				plot coordinates {(0.45cm,0cm)};
				\draw[color=TUDa-9a, only marks, mark=o, mark size=1.75pt]
				plot coordinates {(0.60cm,0cm)};
			}
		}
		\addlegendentry{Measurement}
	\end{axis}
\end{tikzpicture}
		\vspace{-0.3cm}
		\caption{Locked-rotor torque over phase voltage. Measurement data from \cite{Heidarikani_2024aa}.}
		\label{fig:examples:im:lockedRotor}
	\end{subfigure}\\
	\begin{subfigure}[B]{0.33\textwidth}
		\centering
		\begin{tikzpicture}[spy using outlines=	{rectangle, magnification=2.5, connect spies}]
	\pgfplotsset{every axis/.append style={font=\footnotesize}}
	\begin{axis}[%
		width=6.25cm,
		height=4cm,
		scale only axis=false,
		xmin=0,
		xmax=3000,
		ymax=100,
		ytick distance = 50,
		each nth point=1,
		tick label style={
			/pgf/number format/.cd,
			/pgf/number format/fixed,
			1000 sep = {},
		},
		xlabel={Rotor speed (rpm)},
		ylabel = {Torque (Nm)},
		xlabel style={yshift=0.25cm},
		ylabel style={yshift=-0.5cm},
		xmajorgrids,
		ymajorgrids,
		legend style={at={(1.0,1.0)}, anchor=north east, legend cell align=left, align=left, draw=white!15!black, nodes={scale=0.75}, column sep=2pt,row sep=-0.1cm,inner sep = 0pt}
		]
		
		\addplot [color=TUDa-1b, line width=0.5pt]
		table[x=rpm,y=torque,col sep=comma] {images/im/data/speed_torque_sim.txt};
		\addlegendentry{IGA Simulation}
		
		\addplot [color=TUDa-9b, line width=0.5pt,dash pattern={on 2pt off 1pt}]
		table[x=rpm,y=torque,col sep=comma] {images/im/data/SpeedTorqueSteinmetz.txt};
		\addlegendentry{Steinmetz Circuit}
		
		\addplot [color=black, only marks, mark=x, mark size=0.75pt, line width=0.15pt,mark options={opacity=0.65}]
		table[x=Speed,y=Torque,col sep=comma] {images/im/data/speed_torque_meas.txt};
		\addlegendentry{Measurement}
		
		\coordinate (spypoint) at (axis cs:1500,-1);
		\coordinate (magnifyglass) at (rel axis cs:0.01,0.02);
		
	\end{axis}
	
	\spy [black, width=0.6cm, height=1.6cm] on (spypoint) in node[fill=white,anchor=south west] at (magnifyglass);
	
\end{tikzpicture}
		\caption{Speed-torque characteristic at \SI{50}{\hertz} and \SI{230}{\volt rms} phase voltage. Measurement data courtesy of Kourosh Heidarikani.}
		\label{fig:examples:im:speedTorque}
	\end{subfigure}
	\begin{subfigure}[B]{0.33\textwidth}
		\centering
		\begin{tikzpicture}
	\pgfplotsset{every axis/.append style={font=\footnotesize}}
	\begin{axis}[%
		width=6cm,
		height=4cm,
		scale only axis=false,
		xmin=0,
		xmax=0.3,
		each nth point=1,
		xlabel={$\text{Time (s)}$},
		ylabel = {RPM (min$^{-1}$)},
		ymin=0,
		xtick={0,0.05,0.1,0.15,0.2,0.25,0.3},
		tick label style={
			/pgf/number format/.cd,
			/pgf/number format/fixed,
			/pgf/number format/precision=5,
			1000 sep = {},
		},
		xlabel style={yshift=0.25cm},
		ylabel style={yshift=-0.4cm},
		xmajorgrids,
		ymajorgrids,
		legend columns=1,
		legend style={at={(1.0,0.0)}, anchor=south east, legend cell align=left, align=left, draw=white!15!black, nodes={scale=0.8}, column sep=2pt,inner sep=1pt,row sep=-0.1cm},
		]
		\addplot [color=TUDa-1b, line width=0.5pt]
		table[x=Time,y=RPM,col sep=comma] {images/im/data/NumericStartup.txt};
		\addlegendentry{IGA Simulation}
		
		\addplot [color=TUDa-9b, line width=0.5pt,dash pattern={on 2pt off 1pt}]
		table[x=Time,y=RPM,col sep=comma] {images/im/data/SteinmetzStartup.txt};
		\addlegendentry{Steinmetz Circuit}
	\end{axis}
\end{tikzpicture}%
		\caption{Direct on-line comparison of numerical model versus Steinmetz model.}
		\label{fig:examples:im:startup:speed}
	\end{subfigure}
	\begin{subfigure}[B]{0.33\textwidth}
		\centering
		\begin{tikzpicture}
	\pgfplotsset{every axis/.append style={font=\footnotesize}}
	\begin{axis}[%
		width=6.15cm,
		height=4cm,
		scale only axis=false,
		xmin=0,
		xmax=0.3,
		each nth point=1,
		xlabel={$\text{Time (s)}$},
		ylabel = {Torque (Nm)},
		xtick={0,0.05,0.1,0.15,0.2,0.25,0.3},
		tick label style={
			/pgf/number format/.cd,
			/pgf/number format/fixed,
			/pgf/number format/precision=5,
			1000 sep = {},
		},
		xlabel style={yshift=0.25cm},
		ylabel style={yshift=-0.5cm},
		xmajorgrids,
		ymajorgrids,
		legend columns=1,
		legend style={at={(1.0,1.0)}, anchor=north east, legend cell align=left, align=left, draw=white!15!black, nodes={scale=0.8}, column sep=2pt,inner sep=1pt,row sep=-0.1cm},
		]
		
		\addplot [color=TUDa-1b, line width=0.2pt]
		table[x=Time,y=Torque,col sep=comma] {images/im/data/NumericStartup.txt};
		\addlegendentry{IGA Simulation}
		
		\addplot [color=TUDa-9b, line width=0.5pt,dash pattern={on 2pt off 1pt}]
		table[x=Time,y=Torque,col sep=comma] {images/im/data/SteinmetzStartup.txt};
		\addlegendentry{Steinmetz Circuit}	
	\end{axis}
\end{tikzpicture}
		\caption{Comparison of transient torque for the numerical and analytical models.}
		\label{fig:examples:im:startup:torque}
	\end{subfigure}\\
	\caption{Simulation setup and results for the IM example. The machine from \cite{Muetze_2025aa} is modeled in IGA and coupled to electric circuits. Various operating points are computed and the Steinmetz model is calculated and compared to simulations and measurements.}
	\label{fig:examples:im:res}
\end{figure*}



\subsection{Induction Machine}
\label{sec:Examples:IM}
\noindent
The next example characterizes the four-pole IM from~\cite{Muetze_2025aa} and compares the simulations with measurement data found in~\cite{Heidarikani_2024aa}. The machine is shown in \cref{fig:examples:im:geometry} with materials, boundary conditions, and circuit connections. The model is reduced to a quarter with antiperiodic symmetry conditions. The IGA patches and meshes are again highlighted. The stator is excited through stranded conductors connected to the three-phase star connection shown in \cref{fig:examples:im:statorCircuit}. The rotor bars are connected through solid conductors to the antiperiodic squirrel-cage circuit from \cref{fig:examples:im:rotorCircuit}. Rotor and stator are again coupled with Harmonic Mortaring.

First, the rotor is assumed to be locked and the whole motor is solved harmonically with a common frequency. The resulting torque values are compared in \cref{fig:examples:im:lockedRotor} for different excitation voltages and frequencies. The averaged torque values are in good agreement. Exemplary flux line and current density plots are shown in \cref{fig:examples:im:ShortCircuit:FluxLines} and \cref{fig:examples:im:ShortCircuit:CurrentDensity}, respectively.

A typical task for induction machines is to compute the speed-torque characteristic. For this, the rotor is solved with a fundamental frequency depending on the slip. The implementation of Harmonic Balance is general enough to allow for different fundamentals of different equation systems. A sweep of the rotor frequencies is enough to obtain the speed-torque characteristic from \cref{fig:examples:im:speedTorque}. Simulations and measurements agree with $\approx$\SI{10}{\percent} differences.

The Steinmetz equivalent circuit is computed from the locked-rotor and no-load operating conditions \cite[Ch.~6.6]{Umans_2013aa}. \cref{tab:simulation:im:values} shows an acceptable agreement to the measured reference values from \cite{Muetze_2025aa}.
\begin{table}[t!]
	\centering
	\caption{Comparison of simulated and measured Steinmetz circuit parameters at \SI{50}{\hertz} for the IM under consideration. Reference values from \cite{Muetze_2025aa}.}
	\begin{tabular}{l|c|c|c|c|}
		\cline{2-5}
		& $L_\mathrm{h}$ & $L_\mathrm{\sigma,st}$ & $R_\mathrm{rt}$ & $L_\mathrm{\sigma,\mathrm{rt}}$ \\
		\hline
		\multicolumn{1}{|l|}{Simulation} & \SI{248}{\milli\henry} & \SI{9.0}{\milli\henry} & \SI{1.6315}{\ohm} & \SI{9.0}{\milli\henry} \\
		\hline
		\multicolumn{1}{|l|}{Reference} & \SI{226}{\milli\henry} & \SI{9.6}{\milli\henry} & \SI{1.7787}{\ohm} & \SI{8.9}{\milli\henry} \\
		\hline
	\end{tabular}
	\label{tab:simulation:im:values}
	\vspace{-10pt}
\end{table}
Finally, the transient direct on-line startup from \cref{fig:examples:im:startup:speed} is a good way to validate that the correct speed in the steady state is reached. The corresponding torque is shown in \cref{fig:examples:im:startup:torque}.

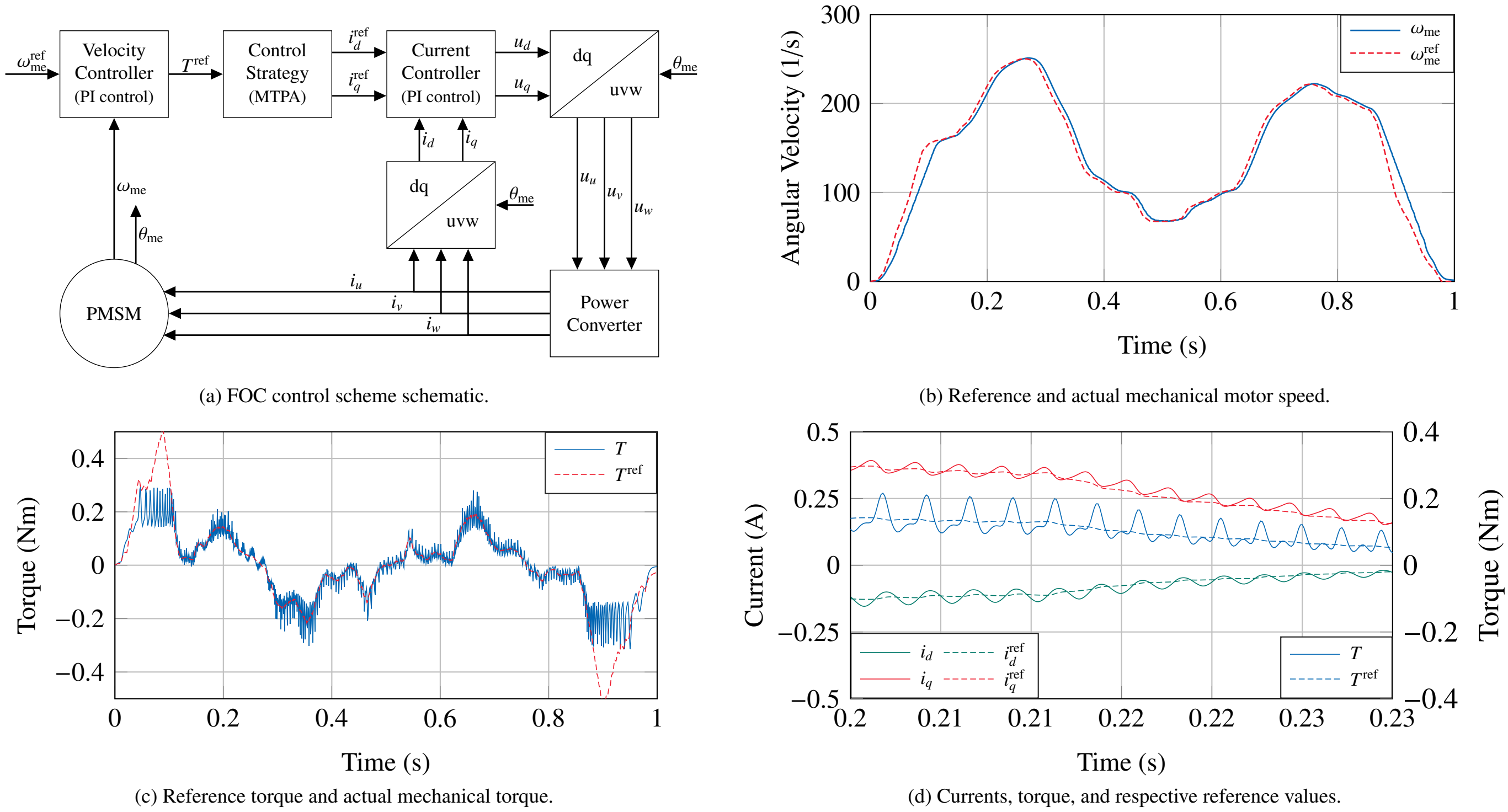
\begin{figure*}[t!]
	\captionsetup[subfigure]{justification=centering}
	\begin{subfigure}[B]{0.45\textwidth}
		\centering
		\scalebox{0.65}{
			\tikzset{
	block/.style={
		draw,
		rectangle,
		align=center,
		minimum height=1.6cm,
		minimum width=2cm,
		inner sep=5pt
	},
	signal/.style={
		->,
		line width=4.5pt,
		-{Triangle[length=2.25mm]},
		thick,
		inner sep=1pt,
	}
}%
\begin{tikzpicture}[node distance=1.0cm and 1.0cm]
	
	\newcommand{\mech}{\mathrm{me}}
	\newcommand{\REF}{\mathrm{ref}}
	
	
	\node[block] (velocity) {
		Velocity \\ Controller\\
		{\small (PI control)}
	};
	
	\node[block, right=of velocity] (mtpa) {
		Control \\ Strategy\\
		{\small (MTPA)}
	};
	
	\node[block, right=of mtpa] (current) {
		Current \\ Controller\\
		{\small (PI control)}
	};
	
	\node[block, right=of current,
	path picture={
		\draw (path picture bounding box.north east)
		-- (path picture bounding box.south west);
	}] (invpark) {};

	\node at ($(invpark.north west)!0.3!(invpark.south east)$) {dq};
	\node at ($(invpark.north west)!0.7!(invpark.south east)$) {uvw};
	
	\node[block, below=2.8cm of invpark] (converter) {
		Power \\ Converter 
	};
	
	\node[block,circle] (pmsm) at ($(velocity.center |- converter.center)$) {PMSM};
	
	\node[block, below=0.8cm of current,
	path picture={
		\draw (path picture bounding box.north east)
		-- (path picture bounding box.south west);
	}] (park) {};

	\node at ($(park.north west)!0.3!(park.south east)$) {dq};
	\node at ($(park.north west)!0.7!(park.south east)$) {uvw};

	
	\draw [signal] ([xshift=-1cm]velocity.west) -- node[signal,midway,above] {$\omega_\mech^\REF$} (velocity.west);
	
	\draw [signal] ([yshift=0.cm]velocity.east) -- node[signal,midway,above] {$T^\REF$} ([yshift=0.cm]mtpa.west);

	\draw [signal] ([yshift=0.4cm]mtpa.east) -- node[signal,midway,above,inner sep=1pt] {$i_d^\REF$} ([yshift=0.4cm]current.west);
	\draw [signal] ([yshift=-0.4cm]mtpa.east) -- node[signal,midway,above,inner sep=1pt] {$i_q^\REF$} ([yshift=-0.4cm]current.west);

	\draw [signal] ([yshift=0.4cm]current.east) -- node[signal,midway,above] {$u_d$} ([yshift=0.4cm]invpark.west);
	\draw [signal] ([yshift=-0.4cm]current.east) -- node[signal,midway,above] {$u_q$} ([yshift=-0.4cm]invpark.west);
	
	\draw [signal] ([xshift=-0.5cm]invpark.south) -- node[signal,midway,right,pos=0.4] {$u_u$} ([xshift=-0.5cm]converter.north);
	\draw [signal] ([xshift=0cm]invpark.south) -- node[signal,midway,right,pos=0.5] {$u_v$} ([xshift=0cm]converter.north);
	\draw [signal] ([xshift=0.5cm]invpark.south) -- node[signal,midway,right,pos=0.6] {$u_w$} ([xshift=0.5cm]converter.north);
	
	\draw[signal] ([yshift=0.4cm]converter.west) -- node[right, pos=0.5,above]  {$i_u$} ([yshift=0.4cm,xshift=-0.1cm]pmsm.east);
	\draw[signal] (converter.west) -- node[right, pos=0.4,above]  {$i_v$} (pmsm.east);
	\draw[signal] ([yshift=-0.4cm]converter.west) -- node[right, pos=0.3,above]  {$i_w$} ([yshift=-0.4cm,xshift=-0.1cm]pmsm.east);
	
	\draw[signal] ([yshift=0.4cm]converter.west) -| node[right]  {} ([xshift=-0.5cm]park.south);
	\draw[signal] (converter.west) -| node[right]  {} (park.south);
	\draw[signal] ([yshift=-0.4cm]converter.west) -| node[right]  {} ([xshift=0.5cm]park.south);
	
	\draw [signal] ([xshift=-0.4cm]park.north) -- node[signal,midway,right] {$i_d$} ([xshift=-0.4cm]current.south);
	\draw [signal] ([xshift=0.4cm]park.north) -- node[signal,midway,right] {$i_q$} ([xshift=0.4cm]current.south);
	
	\draw [signal] ([xshift=0.7cm]park.east) -- node[signal,midway,above,pos=0.3] {$\theta_\mech$} (park.east);
	
	\draw [signal] ([xshift=0.7cm]invpark.east) -- node[signal,midway,above,pos=0.3] {$\theta_\mech$} (invpark.east);
	
	\draw [signal] (pmsm.north) -- node[signal,midway,right] {$\omega_\mech$} (velocity.south);
	
	\draw [signal] ([xshift=0.4cm,yshift=-0.1cm]pmsm.north) -- node[signal,midway,right] {$\theta_\mech$} ([xshift=0.4cm,yshift=1cm]pmsm.north);
	
\end{tikzpicture}%
		}
		\caption{FOC control scheme schematic.}
		\label{fig:examples:driveCycle:control}
	\end{subfigure}
	\hfill
	\begin{subfigure}[B]{0.53\textwidth}
		\centering
		\begin{tikzpicture}
		
	\begin{axis}[%
		width=7cm,
		height=3.2cm,
		scale only axis,
		xmin=0,
		xmax=1,
		each nth point=1,
		tick label style={font=\small},
		xlabel={$\text{Time (s)}$},
		ylabel = {Angular Velocity (1/s)},
		ymin=0,
        ymax=300,
		xlabel style={yshift=0cm,font=\small},
		ylabel style={yshift=-0.3cm,font=\small},
		xmajorgrids,
		ymajorgrids,
		legend style={at={(1.0,1.0)}, anchor=north east, legend cell align=left, align=left, draw=white!15!black, nodes={scale=0.65}, column sep=2pt}
		]
		
		\addplot [color=TUDa-1b, line width=0.5pt]
		table[x=Time,y=Omega,col sep=comma] {images/pmsm/data/wltp_1e4_00_01.txt};
		\addlegendentry{$\omegaMech$}
		
		\addplot [color=TUDa-9b, line width=0.5pt, dash pattern={on 2pt off 1pt}]
		table[x=Time,y=OmegaRef,col sep=comma] {images/pmsm/data/wltp_1e4_00_01.txt};
		\addlegendentry{$\omegaMechRef$}

	\end{axis}

\end{tikzpicture}
		\caption{Reference and actual mechanical motor speed.}
		\label{fig:examples:driveCycle:speed}
	\end{subfigure} \\
	\begin{subfigure}[B]{0.45\textwidth}
		\centering
		\begin{tikzpicture}
    
    \begin{axis}[%
        width=6.5cm,
        height=3.2cm,
        scale only axis,
        xmin=0,
        xmax=1,
        ymax=0.5,
        ymin=-0.5,
        each nth point=1,
        tick label style={font=\small},
        tick label style={
            /pgf/number format/.cd,
            /pgf/number format/fixed,
            1000 sep = {},
        },
        xlabel={$\text{Time (s)}$},
        ylabel = {Torque (Nm)},
        xlabel style={yshift=0cm,font=\small},
        ylabel style={yshift=-0.2cm,font=\small},
        xmajorgrids,
        ymajorgrids,
        legend style={at={(1.0,1.0)}, anchor=north east, legend cell align=left, align=left, draw=white!15!black, nodes={scale=0.65}, column sep=2pt}
        ]
        
        \addplot [color=TUDa-1b, line width=0.3pt]
        table[x=Time,y=Torque,col sep=comma] {images/pmsm/data/wltp_1e4_00_01.txt};
        \addlegendentry{$T$}
        
        \addplot [color=TUDa-9b, line width=0.3pt, dash pattern={on 2pt off 1pt}]
        table[x=Time,y=TorqueRef,col sep=comma] {images/pmsm/data/wltp_1e4_00_01.txt};
        \addlegendentry{$\Tref$}

    \end{axis}
    
\end{tikzpicture}%
		\vspace{-0.2cm}
		\caption{Reference torque and actual mechanical torque.}
		\label{fig:examples:driveCycle:torque}%
	\end{subfigure} 
	\hfill
	\begin{subfigure}[B]{0.53\textwidth}
		\centering
		\begin{tikzpicture}
	
	\begin{axis}[%
		width=6.5cm,
		height=3.2cm,
		scale only axis,
		xmin=0.2,
		xmax=0.23,
		each nth point=1,
		tick label style={font=\small},
		xlabel={$\text{Time (s)}$},
		ylabel = {Current (A)},
		ymin=-0.5,
		ymax=0.5,
		ytick={-0.5,-0.25,0,0.25,0.5},
		xlabel style={yshift=0cm,font=\small},
		ylabel style={yshift=-0.1cm,font=\small},
		xmajorgrids,
		ymajorgrids,
		legend columns=2,
		legend style={at={(0.0,0.0)}, anchor=south west, legend cell align=left, align=left, draw=white!15!black, nodes={scale=0.65}, column sep=2pt},
		]
		
		\addplot [color=TUDa-3d, line width=0.3pt]
		table[x=Time,y=Id,col sep=comma] {images/pmsm/data/wltp_1e4_20_23.txt};
		\addlegendentry{$i_d$}
		
		\addplot [color=TUDa-3d, line width=0.3pt, dash pattern={on 2pt off 1pt}]
		table[x=Time,y=IdRef,col sep=comma] {images/pmsm/data/wltp_1e4_20_23.txt};
		\addlegendentry{$i_d^\mathrm{ref}$}
		
		\addplot [color=TUDa-9b, line width=0.3pt]
		table[x=Time,y=Iq,col sep=comma] {images/pmsm/data/wltp_1e4_20_23.txt};
		\addlegendentry{$i_q$}
		
		\addplot [color=TUDa-9b, line width=0.3pt, dash pattern={on 2pt off 1pt}]
		table[x=Time,y=IqRef,col sep=comma] {images/pmsm/data/wltp_1e4_20_23.txt};
		\addlegendentry{$i_q^\mathrm{ref}$}
		
	\end{axis}
	
	\begin{axis}[%
		width=6.5cm,
		height=3.2cm,
		scale only axis,
		xmin=0.2,
		xmax=0.23,
		each nth point=1,
		ymin=-0.4,
		ymax=0.4,
		ytick={-0.4,-0.2,0,0.2,0.4},
		legend style={at={(1.0,0.0)}, anchor=south east, legend cell align=left, align=left, draw=white!15!black, nodes={scale=0.65}, column sep=2pt},
		axis x line=none,
		ylabel near ticks, 
		yticklabel pos=right,
		ylabel = {Torque (Nm)}
		]
		
		\addplot [color=TUDa-1b, line width=0.3pt]
		table[x=Time,y=Torque,col sep=comma] {images/pmsm/data/wltp_1e4_20_23.txt};
		\addlegendentry{$T$}

		\addplot [color=TUDa-1b, line width=0.3pt, dash pattern={on 2pt off 1pt}]
		table[x=Time,y=TorqueRef,col sep=comma] {images/pmsm/data/wltp_1e4_20_23.txt};
		\addlegendentry{$\Tref$}
	\end{axis}
\end{tikzpicture}%
%
		\vspace{-0.2cm}
		\caption{Currents, torque, and respective reference values.}
		\label{fig:examples:driveCycle:current}%
	\end{subfigure} 
	\caption{Simulation of a drive cycle for the fully coupled PMSM model including field-circuit coupling to a stator circuit which is driven by FOC logic. }
	\label{fig:examples:driveCycle}
\end{figure*}

\subsection{PMSM Drive Cycle with Field Oriented Control}
\label{sec:Examples:DriveCycle}
\noindent
In the previous examples, we motivated the code structure and validated the framework. The last example presents a hypothetical scenario that demonstrates the possibilities of how the modular AMIGA structure can be extended. Using the PMSM characterization from \cref{sec:Examples:PMSM}, we want to enhance the model by including a simple Field Oriented Control (FOC) logic and run a predefined drive cycle. 

The control scheme for this task is shown in \cref{fig:examples:driveCycle:control}. Depending on the speed difference, a PI controller adjusts the reference torque $\Tref$. The new unknowns (here the integrated speed error and reference torque) can be modularly defined in a new equation element which has its own primitive contributions. The same holds for all blocks from \cref{fig:examples:driveCycle:control}. 

The reference currents $(i_d^\mathrm{ref}, i_q^\mathrm{ref})$ directly follow from the MTPA relationship from \cref{fig:examples:pmsm:mtpa}. The $d$--$q$ voltages are again set through PI controllers depending on the respective current error. The $d$--$q$ voltages are transformed to instantaneous $u$--$v$--$w$ values depending on the mechanical position $\theta_\mathrm{me}$ using the inverse Park transformation. Finally, the voltages are directly set to the three-phase stator circuit which is coupled to the PMSM field model with stranded conductors. 

The fully coupled model is simulated using a (scaled) part of the WLTP drive cycle \cite{UN_2021aa}. The reference and actual motor velocity are plotted in \cref{fig:examples:driveCycle:speed}. 
The simulated speed follows the reference speed with a short delay as expected from the PI control. The corresponding torque values are shown in~\cref{fig:examples:driveCycle:torque}. The instantaneous torque oscillates around its reference value due to the position-dependent torque ripple. This behavior would be lost if the machine was modeled with analytical relationships only. 
A more detailed examination of the torque ripple and the $d$--$q$ currents can be found in \cref{fig:examples:driveCycle:current}. It can be observed that the currents are also affected by the stator slotting.

Overall, the example shows that existing code can be reused and extended without problems. Here, each block from the control scheme represents an \texttt{EQS\_Element} which locally defines its unknowns, external dependencies, and contributions to the equation system. Even though the fully coupled model is fairly complex, the code is manageable through its modular structure. 


\section{Impact}
\label{sec:Impact}
\noindent
AMIGA provides a modular and flexible framework for simulating electric machines. There are ample use cases for the software thanks to the general implementation of electric circuits, conventional FE discretization, advanced IGA modeling, and arbitrary field-circuit and rotational coupling. Together with a modular definition of boundary conditions as well as static, harmonic, and transient solvers, AMIGA has the potential to significantly facilitate the electric machine design process. Researchers may use the code to try and study new numerical methods. For machine designers, established techniques are available as well. Finally, teachers and students may find the structured and accessible implementations helpful for teaching and understanding electric machine simulations.

In summary, the main contributions are as follows:
\begin{itemize}
	\item \textbf{Promoting IGA for electric machine design:} IGA is well suited for highly accurate electric machine simulations due to exact mapping and basis function with high continuity. The geometry definition via patches removes the need for meshing. The framework provides several fully parametrized rotor and stator geometries for, e.g., PMSMs, IMs, and SynRMs. In addition, these geometries may be exported and reused in other tools.
	\item \textbf{Compatibility with standard FE:} If a conventional FE model is more suitable for some reason, AMIGA also supports triangular meshes. In particular, meshes from FEMM and gmsh may be imported. This allows existing models to be reused and enhanced with field-circuit and rotational coupling, or multi-harmonic and transient solvers.
	\item \textbf{Modular design and extensibility:} The general implementation with primitive stamps enables a modular object-oriented design that allows for high reusability and extensibility of existing code. The various examples and self-explanatory coding style facilitate user-friendliness and understanding of the methods.
\end{itemize}

\noindent
So far, AMIGA has been used mostly internally within the CREATOR project \cite{Schops_2026aa} for academic research purposes. For example, it has been used in the context of gradient-based optimization \cite{Wiesheu_2024aa,Wiesheu_2024ab,Komann_2024aa,Komann_2026aa,Blumrich_2026ab}, adaptive refinement \cite{Grendas_2024aa,Grendas_2026aa}, co-simulation of field-circuit coupled problems \cite{Wiesheu_2026ab}, space-time simulations \cite{Reichelt_2025aa}, and machine learning \cite{Partovizadeh_2025aa,Backmeyer_2025ab,Zorzetto_2026aa,Partovizadeh_2026aa}. The framework has been continuously improved and tested such that it is now ready for a wider audience.

\section{Limitations and Further Functionality}
\label{sec:Limitations}
\noindent
AMIGA's main focus lies on 2D Cartesian simulations. Therefore, 3D or 2D axisymmetric simulations are not natively supported. Furthermore, there is no common user interface, although there are many predefined functions for plotting geometry, magnetic fields, current densities, etc. To still make its usage as simple as possible, AMIGA often relies on MATLAB's \texttt{arguments} input structure, i.e., functions directly check that the inputs have the correct types and provide auto-suggestions. At the same time, this is the main reason why the open-source variant Octave is not supported, besides other small incompatibilities. It was decided to prioritize user-friendliness over compatibility. 

The main application of the code is for small- to mid-sized problems with the number of DOFs ranging from $10$k to $100$k. Larger models are possible but might encounter memory issues as the vectorized implementation assembles the matrices for each material at once. In terms of speed, the code is comparable to the latest FEMM implementation using Qt. 

For the IGA implementations, local refinement is currently not supported. However, the IGA examples so far have shown reasonable speed and accuracy even with global refinement.

Apart from the presented functionality, the code framework includes thermal and linear elastomechanical simulations. These are not covered in this paper as the core focus is on low-frequency electromagnetism. For simplicity, the state equation~\eqref{eq:Software:StateEq} has no dependency on $\StateVecDer$, which could be a useful generalization in the future, e.g., for coupled multiphysical problems.

Another powerful function of AMIGA comes from its optimization capabilities. These are not discussed in more detail, as the topic is more advanced and the usage might change in the future. However, already now the code supports gradient-based optimization of magnetostatic IGA problems with examples provided. Similar to the primitive stamps, the derivatives are locally defined and enable efficient parameter and shape optimization. This can be used to simultaneously optimize parameters and surfaces to reduce torque ripple and material cost, see~\cite{Wiesheu_2024aa}.

\section{Conclusions}
\label{sec:Conclusions}

\noindent
This paper introduced the basic usage and functionality of AMIGA -- A Magnetic Isogeometric Analysis framework for simulating electric machines. We have motivated the general structure based on primitive stamps, which enable a modular design. AMIGA provides advanced implementations for electric circuits, field discretizations with FE and IGA, field-circuit coupling, rotor-stator coupling, and more. A general implementation of boundary conditions has been described, which integrates seamlessly into the modular design and works well with coupled systems. The structure allows abstract implementations of static, harmonic, and transient solvers that can be used regardless of the underlying physical system. 

Several examples have been presented that explain the usage of the software and its possible applications. The concept of equation systems and elements has been introduced using a rectifier circuit as an example, followed by a field-circuit coupled transformer model from FEMM. The feasibility of using IGA for electric machines has been demonstrated by characterizing PMSM and IM models which were validated with measurements. Finally, a transient drive cycle for the fully coupled PMSM has been simulated based on the previously calculated MTPA curve.

AMIGA is intended for researchers and learners who want to understand advanced and conventional methods for simulating electric machines. At the same time, experienced machine designers may also benefit from AMIGA's performant implementation and compatibility with FEMM.

\section*{Acknowledgments}
\label{sec:Acknowledgments}
\noindent
The work is supported by the joint DFG/FWF Collaborative Research Centre CREATOR (CRC – TRR361/F90) at TU Darmstadt, TU Graz and JKU Linz as well as the Graduate
School CE within the Centre for Computational Engineering at TU Darmstadt. 

\epigraph{Everybody knows the curse of PhD codes.}{\textit{A reviewer during CREATOR project defense.}}

\end{document}